\documentclass[11pt]{article}
\usepackage{latexsym}
\usepackage{amsmath}
\usepackage{amssymb}
\usepackage{hyperref}
\hypersetup{
	colorlinks=true,
	linkcolor=cyan,
	citecolor=cyan,
	filecolor=magenta,
	urlcolor=cyan,
}

\numberwithin{equation}{section}

\makeatletter
\newcommand\xleftrightarrow[2][]{%
	\ext@arrow 9999{\longleftrightarrowfill@}{#1}{#2}}
\newcommand\longleftrightarrowfill@{%
	\arrowfill@\leftarrow\relbar\rightarrow}
\makeatother

\title{
	Combined bosonic and fermionic T-duality of type IIB superstring with $\theta,\bar{\theta}$-dependent Rarita-Schwinger fields
	\thanks{Work supported in part by the Serbian Ministry of Science, Technological Development and Innovation.}}
\author{S. Dedi\'c, B. Nikoli\'c, D. Obri\'c \thanks{email: sonjadedic@protonmail.com, bnikolic@ipb.ac.rs, dobric@ipb.ac.rs}\\
{\it Institute of Physics, University of Kragujevac, Radoja Domanovi\'ca 12, Serbia}\\
{\it Institute of Physics Belgrade, University of Belgrade, Pregrevica 118, Serbia}}
\date{}

\begin{document}

\maketitle

\begin{abstract}
Can bosonic spacetime coordinates emerge from the anticommutator of fermionic supercoordinates via closed-superstring T-duality? Earlier investigations with bosonic-coordinate-dependent Ramond-Ramond fluxes failed to realize this longstanding conjecture, leaving dual fermionic coordinates strictly anticommuting. Here we study combined bosonic and fermionic T-dualization of the pure spinor type IIB superstring in on-shell supergravity backgrounds with Rarita-Schwinger gravitino fields depending linearly on the fermionic coordinates $\theta^\alpha$ and $\bar{\theta}^\alpha$. Applying the generalized Buscher procedure along both sequential duality paths, we prove that bosonic and fermionic T-dualities commute and yield a unique non-local dual theory. Crucially, the dual superspace exhibits constant graded nonassociativity and fermionic non-anticommutativity linearly proportional to the initial bosonic coordinates $x^\mu$---and to bosonic winding numbers around compact dimensions.
\end{abstract}

\section{Introduction}

The idea that bosonic spacetime coordinates and momenta might emerge from a more fundamental fermionic algebraic substructure dates back to the early work of Schwarz and van Nieuwenhuizen \cite{SchwarzVanNieuwenhuizen}. Working within a supersymmetric particle model, they proposed that bosonic coordinates could be realized through anticommutation (or graded Poisson bracket) relations of fermionic coordinates, while brackets among bosonic coordinates and mixed bosonic-fermionic brackets remain trivial. Two decades later, de Boer, Grassi, and van Nieuwenhuizen \cite{deBoerGrassiVanNieuwenhuizen} (generalizing four-dimensional Ramond-Ramond (RR) graviphoton superspace deformations \cite{OoguriVafa2003,Seiberg2003}) and Grassi and Tamassia \cite{GrassiTamassia} conjectured within covariant string theory that non-anticommutative superspace deformations should naturally arise in the presence of RR background fluxes, suggesting in particular that a linearly coordinate-dependent RR field strength could induce fermionic non-anticommutativity proportional to the bosonic coordinates, accompanied by a richer hierarchy of deformed superspace brackets.

Superstring theory, consistently formulated in ten-dimensional target superspace \cite{BeckerBeckerSchwarz,GreenSchwarzWitten}, provides a natural arena in which noncommutative and nonassociative target-space geometries emerge dynamically. While open strings propagating in a constant metric and Kalb-Ramond $B$-field develop noncommutativity at their endpoints as a consequence of mixed Neumann-Dirichlet boundary conditions \cite{SeibergWitten,CornalbaSchiappa1,CornalbaSchiappa2}, closed strings possess no endpoints and therefore remain commutative in purely constant backgrounds. For closed strings, noncommutative and nonassociative deformations instead arise through target-space duality (T-duality) in coordinate-dependent, weakly curved backgrounds \cite{Lust2010,Blumenhagen2011,Andriot2013,NikolicObric2018,NikolicObric2019}. T-duality connects physically equivalent string theories compactified on circles of dual radii $R$ and $\alpha'/R$ \cite{GiveonPorratiRabinovici,AlvarezAlvarezGaumeLozano}, mapping geometric fluxes into non-geometric $Q$- and $R$-fluxes in which the T-dual coordinates become non-local linear combinations of the initial coordinates and their canonically conjugate momenta.

At the worldsheet sigma-model level, the systematic framework for constructing T-dual actions and transformation laws along isometry directions is the Buscher procedure \cite{Buscher1,Buscher2}. In its standard form, one identifies a global translational symmetry, localizes it by replacing worldsheet partial derivatives with gauge-covariant derivatives, adds a Lagrange multiplier term enforcing flatness of the worldsheet gauge connection so that the number of physical degrees of freedom is preserved, fixes the local shift symmetry by setting the original coordinates to constants, and finally integrates out the worldsheet gauge fields. When the background fields depend explicitly on the coordinates being dualized, the standard Buscher prescription must be extended to the generalized Buscher procedure \cite{DavidovicSazdovic2014,DavidovicNikolicSazdovic2014,DavidovicNikolicSazdovic2015,DavidovicSazdovic2015}: in order to maintain local gauge invariance (or construct a valid translation-invariant auxiliary action from which the original theory is recovered on the Lagrange multiplier equations of motion), the coordinate arguments of the background fields are replaced by gauge-invariant non-local line integrals of the covariant derivatives. Varying these non-local invariant coordinates with respect to the worldsheet gauge fields produces additional local terms---commonly referred to as $\beta^\pm$ functions---in the gauge-field equations of motion, which directly govern the noncommutativity and nonassociativity of the T-dual coordinates.

Remarkably, T-duality is not restricted to bosonic target-space directions. In 2008, Berkovits and Maldacena \cite{BerkovitsMaldacena} (see also Beisert, Ricci, Tseytlin, and Wolf \cite{BeisertRicciTseytlinWolf}) discovered fermionic T-duality as a tree-level symmetry of superstring sigma models in supersymmetric backgrounds, mapping a supersymmetric background into another supersymmetric background with transformed RR fluxes and dilaton while explaining the dual superconformal symmetry of planar $\mathcal{N}=4$ super-Yang-Mills scattering amplitudes. Just like bosonic T-duality, fermionic T-duality is implemented via the Buscher procedure along Grassmann-odd translational isometries of the Majorana-Weyl spinor coordinates $\theta^\alpha$ and $\bar{\theta}^\alpha$ \cite{BakhmatovBerman,SfetsosSiamposThompson,NikolicSazdovic2017Fermionic}. A key technical feature of the second-order pure spinor superstring action in constant or weakly curved backgrounds is the absence of chiral kinetic terms proportional to $\partial_+\theta^\alpha$ and $\partial_-\bar{\theta}^\alpha$, which reflects a local chiral fermionic shift symmetry $\delta\theta^\alpha=\epsilon^\alpha(\xi^+)$, $\delta\bar{\theta}^\alpha=\bar{\epsilon}^\alpha(\xi^-)$. Prior to performing fermionic Buscher T-dualization, this local gauge freedom must be fixed consistently within the BRST formalism by introducing a gauge fermion parametrized by an invertible matrix $\alpha^{\alpha\beta}$ \cite{NikolicSazdovic2017Fermionic,NikolicObric2022Combined,DedicNikolicObric2026}.

In a series of recent articles \cite{NikolicObricSazdovic2022,ObricNikolic2022General,NikolicObric2022Combined,NikolicObric2024Double,DedicNikolicObric2026}, the pure spinor type II superstring was investigated in a background where all physical superfields were held constant except for the RR field strength $F^{\alpha\beta}(x)=f^{\alpha\beta}+C_\mu^{\alpha\beta}x^\mu$, which had an infinitesimal linear dependence on the bosonic coordinates $x^\mu$. Applying the generalized Buscher procedure along the bosonic coordinates---both under shift-isometry restrictions \cite{NikolicObricSazdovic2022} and in the general unconstrained RR case \cite{ObricNikolic2022General}---produced a non-local T-dual theory whose bosonic dual coordinates $y_\mu$ exhibited both noncommutativity and nonassociativity. Extending the analysis to combined bosonic and fermionic T-dualization \cite{NikolicObric2022Combined} (and subsequently to the double superspace formalism \cite{NikolicObric2024Double,DedicNikolicObric2026}) demonstrated that bosonic and fermionic T-dualities commute and revealed non-trivial mixed commutators $\{y_\mu,z_\alpha\}$ and $\{y_\mu,\bar{z}_\alpha\}$ between the bosonic and fermionic T-dual coordinates. However, because the initial background fields did not depend on the fermionic coordinates $\theta^\alpha$ and $\bar{\theta}^\alpha$, the canonical transformation laws for the fermionic dual coordinates remained purely proportional to the initial fermionic momenta, $\partial_\sigma z_\alpha \propto \bar{\pi}_\alpha$ and $\partial_\sigma\bar{z}_\alpha \propto \pi_\alpha$, leaving the fermionic T-dual coordinates strictly anticommutative, $\{z_\alpha,z_\beta\}_+ = \{\bar{z}_\alpha,\bar{z}_\beta\}_+ = 0$. Consequently, an $x^\mu$-dependent RR flux alone does not realize the fermionic non-anticommutativity envisioned in Refs.~\cite{SchwarzVanNieuwenhuizen,deBoerGrassiVanNieuwenhuizen,GrassiTamassia}.

This result naturally motivates turning to backgrounds in which physical superfields carry explicit dependence on the fermionic coordinates $\theta^\alpha$ and $\bar{\theta}^\alpha$ in accordance with the pure spinor supergravity constraints \cite{BerkovitsHowe,GrassiPolicastroVanNieuwenhuizen1,GrassiPolicastroVanNieuwenhuizen2,GrassiPolicastroVanNieuwenhuizen3,GrassiTamassia}. Indeed, in the pure spinor vertex operator formulation of Grassi and Tamassia \cite{GrassiTamassia}, a nonzero constant RR field strength $f^{\alpha\beta}$ couples directly to the supercovariant derivatives of the Rarita-Schwinger gravitino superfields $\bar{E}_\mu{}^\alpha$ and $E^\alpha{}_\mu$ through the supergravity consistency equations $D_\alpha\bar{E}_\mu{}^\beta - (\Gamma_\mu)_{\alpha\gamma}f^{\gamma\beta}=0$ and $\bar{D}_\alpha E^\beta{}_\mu - (\Gamma_\mu)_{\alpha\gamma}f^{\beta\gamma}=0$. The minimal solution consistent with constant metric, Kalb-Ramond, and antisymmetric RR fields is precisely a pair of Rarita-Schwinger superfields depending linearly on $\theta^\alpha$ and $\bar{\theta}^\alpha$, namely $\bar{E}_\mu{}^\alpha(\theta)=\bar{\Psi}_\mu{}^\alpha+(\Gamma_\mu\theta)_\gamma f^{\gamma\alpha}$ and $E^\alpha{}_\mu(\bar{\theta})=\Psi^\alpha{}_\mu+(\Gamma_\mu\bar{\theta})_\gamma f^{\alpha\gamma}$, supplemented by the remaining algebraic consistency conditions $(\Gamma_\mu)_{\alpha\beta}E^\beta{}_\nu=0$ and $(\Gamma_\mu)_{\alpha\beta}\bar{E}_\nu{}^\beta=0$.

In the present paper, we carry out a comprehensive analysis of combined bosonic and fermionic T-duality, graded Poisson bracket non-(anti)commutativity, and nonassociativity for the type IIB pure spinor superstring in this $\theta,\bar{\theta}$-dependent Rarita-Schwinger background, implementing all supergravity consistency conditions and retaining constant and linear terms in the coordinate-dependent parts of the background fields throughout. The paper is organized as follows. In Section~\ref{sec:action}, we review the general pure spinor type IIB superstring action, specify our background superfields, analyze all implications of the supergravity consistency conditions, integrate out the fermionic momenta $\pi_\alpha,\bar{\pi}_\alpha$ to pass to the second-order formalism, and perform BRST gauge fixing of the chiral local fermionic symmetry with a general invertible matrix $\alpha^{\alpha\beta}$. In Section~\ref{sec:path1}, we follow the first T-dualization path ($S \to {}^b S \to {}^{bf} S$), performing bosonic T-dualization along $x^\mu$ followed by the five-step generalized Buscher fermionic T-dualization along $\theta^\alpha,\bar{\theta}^\alpha$, deriving the local fermionic $\beta^\pm$ functions, the fully dualized action ${}^{bf} S$, and all T-dual background fields. In Section~\ref{sec:path2}, we follow the reverse path ($S \to {}^f S \to {}^{fb} S$), performing generalized Buscher fermionic T-dualization first and bosonic T-dualization second, and prove that bosonic and fermionic T-dualities commute both at the level of the actions (${}^{bf} S = {}^{fb} S$) and at the level of the T-dual background fields and transformation laws. In Section~\ref{sec:brackets}, we derive the canonical $\sigma$-derivative transformation laws and compute all equal-$\tau$ graded Poisson brackets and graded Jacobiators among $(y_\mu,z_\alpha,\bar{z}_\alpha)$, analyzing both general worldsheet arguments and the closed-string $2\pi$-winding regime. Section~\ref{sec:conclusion} summarizes our conclusions and outlines future directions, including the double superspace formulation. Technical derivations of the local fermionic $\beta^\pm$ functions and the double worldsheet integration of $\sigma$-derivative graded brackets are presented in Appendices~\ref{app:beta} and~\ref{app:brackets}.

\section{Type II superstring action in pure spinor formulation and choice of background fields}
\label{sec:action}

The starting point of our analysis is the general nonlinear sigma-model action of type II superstring theory in the pure spinor formulation \cite{BerkovitsHowe,GrassiPolicastroVanNieuwenhuizen1,GrassiPolicastroVanNieuwenhuizen2,GrassiPolicastroVanNieuwenhuizen3,GrassiTamassia}. After presenting the general action and superfield content, we introduce our choice of background superfields, enforce the pure spinor supergravity consistency conditions, eliminate the auxiliary fermionic momenta, and fix the residual chiral local fermionic symmetry via the BRST procedure.

\subsection{General form of the pure spinor type II superstring action}

The sigma-model action of the type IIB superstring \cite{GrassiTamassia},
\begin{equation}\label{eq:dejstvo}
S = S_0 + V_{SG}\, ,
\end{equation}
is a sum of the action describing the motion of a free superstring in a flat background,
\begin{equation}\label{eq:S0_action}
S_0 = \int_{\Sigma} d^2\xi \left( \frac{\kappa}{2} \eta_{\mu\nu} \partial_m x^\mu \partial_n x^\nu \eta^{mn} - \pi_\alpha \partial_- \theta^\alpha + \partial_+ \bar{\theta}^\alpha \bar{\pi}_\alpha \right) + S_\lambda + S_{\bar{\lambda}}\, ,
\end{equation}
and the deformation governed by the integrated form of the massless type II supergravity vertex operator,
\begin{equation}\label{eq:vsg}
V_{SG} = \int_{\Sigma} d^2\xi \, (X^T)^M A_{MN} \bar{X}^N\, .
\end{equation}
Here $\kappa = \frac{1}{2\pi\alpha'}$ is the string tension, and $S_\lambda$, $S_{\bar{\lambda}}$ in (\ref{eq:S0_action}) are the free-field actions for the pure spinor ghosts,
\begin{equation}\label{eq:Slambda}
S_\lambda = \int_{\Sigma} d^2\xi \, \omega_\alpha \partial_- \lambda^\alpha\, , \qquad S_{\bar{\lambda}} = \int_{\Sigma} d^2\xi \, \bar{\omega}_\alpha \partial_+ \bar{\lambda}^\alpha\, ,
\end{equation}
where $\lambda^\alpha$ and $\bar{\lambda}^\alpha$ are bosonic pure spinors satisfying the pure spinor constraints
\begin{equation}\label{eq:ps_constraint}
\lambda^\alpha (\Gamma^\mu)_{\alpha\beta} \lambda^\beta = \bar{\lambda}^\alpha (\Gamma^\mu)_{\alpha\beta} \bar{\lambda}^\beta = 0\, ,
\end{equation}
while $\omega_\alpha$ and $\bar{\omega}_\alpha$ denote their canonically conjugate momenta.

The worldsheet currents $X^M$ and $\bar{X}^N$ entering the vertex operator (\ref{eq:vsg}) are organized into column vectors
\begin{equation}\label{eq:XM_vectors}
X^M = \begin{pmatrix}
\partial_+ \theta^\alpha\\
\Pi_+^\mu\\
d_\alpha\\
\frac{1}{2} N_+^{\kappa\lambda}
\end{pmatrix},
\qquad
\bar{X}^N = \begin{pmatrix}
\partial_- \bar{\theta}^\beta\\
\Pi_-^\nu\\
\bar{d}_\beta\\
\frac{1}{2} \bar{N}_-^{\rho\sigma}
\end{pmatrix},
\end{equation}
while the background supermatrix $A_{MN}$ has the block structure
\begin{equation}\label{eq:AMN_general}
A_{MN} = \begin{bmatrix}
A_{\alpha\beta} & A_{\alpha\nu} & E_\alpha{}^\beta & \Omega_{\alpha,\rho\sigma} \\
A_{\mu\beta} & A_{\mu\nu} & \bar{E}_\mu{}^\beta & \Omega_{\mu,\rho\sigma}\\
E^\alpha{}_\beta & E^\alpha{}_\nu & P^{\alpha\beta} & C^\alpha{}_{\rho\sigma}\\
\Omega_{\kappa\lambda,\beta} & \Omega_{\kappa\lambda,\nu} & \bar{C}^\beta{}_{\kappa\lambda} & S_{\kappa\lambda,\rho\sigma}
\end{bmatrix},
\end{equation}
following the notation of Ref.~\cite{GrassiTamassia}. Explicitly, the supersymmetric worldsheet components of $X^M$ and $\bar{X}^N$ are given by
\begin{equation}\label{eq:pi+-}
\Pi_+^\mu = \partial_+ x^\mu + \frac{1}{2}\theta^\alpha (\Gamma^\mu)_{\alpha\beta}\partial_+\theta^\beta\, , \qquad
\Pi_-^\mu = \partial_- x^\mu + \frac{1}{2}\bar{\theta}^\alpha (\Gamma^\mu)_{\alpha\beta}\partial_-\bar{\theta}^\beta\, ,
\end{equation}
\begin{align}\label{eq:dalfa}
d_\alpha &= \pi_\alpha - \frac{1}{2} (\Gamma_\mu \theta)_\alpha \left[ \partial_+ x^\mu + \frac{1}{4} (\theta \Gamma^\mu \partial_+ \theta) \right], \nonumber\\
\bar{d}_\alpha &= \bar{\pi}_\alpha - \frac{1}{2} (\Gamma_\mu \bar{\theta})_\alpha \left[ \partial_- x^\mu + \frac{1}{4} (\bar{\theta} \Gamma^\mu \partial_- \bar{\theta}) \right],
\end{align}
and the pure spinor Lorentz currents read
\begin{equation}\label{eq:N_currents}
N_+^{\mu\nu} = \frac{1}{2} \omega_\alpha (\Gamma^{[\mu\nu]})^\alpha{}_\beta \lambda^\beta\, , \qquad \bar{N}_-^{\mu\nu} = \frac{1}{2} \bar{\omega}_\alpha (\Gamma^{[\mu\nu]})^\alpha{}_\beta \bar{\lambda}^\beta\, .
\end{equation}
The two-dimensional worldsheet $\Sigma$ is parametrized by $\xi^m = (\xi^0 = \tau, \xi^1 = \sigma)$ with flat worldsheet metric $\eta^{mn} = \mathrm{diag}(1,-1)$ and Levi-Civita tensor $\epsilon^{10} = -\epsilon^{01} = 1$. Introducing worldsheet light-cone coordinates $\xi^\pm = \frac{1}{2}(\tau \pm \sigma)$, the light-cone partial derivatives take the form $\partial_\pm = \frac{\partial}{\partial \xi^\pm} = \partial_\tau \pm \partial_\sigma$ (so that $\partial_\tau = \frac{1}{2}(\partial_+ + \partial_-)$, $\partial_\sigma = \frac{1}{2}(\partial_+ - \partial_-)$, and $\epsilon^{+-} = -\epsilon^{-+} = \frac{1}{2}$). The ten-dimensional target superspace is spanned by bosonic coordinates $x^\mu$ ($\mu = 0,1,\dots,9$) and two Majorana-Weyl spinor coordinates $\theta^\alpha$ and $\bar{\theta}^\alpha$ ($\alpha = 1,2,\dots,16$) of the same chirality in type IIB theory, each possessing $16$ real Grassmann-odd components, while $\pi_\alpha$ and $\bar{\pi}_\alpha$ denote the fermionic variables canonically conjugate to $\theta^\alpha$ and $\bar{\theta}^\alpha$.

In general, every superfield entry of $A_{MN}$ admits an $x^\mu$-dependent lowest component followed by a power-series expansion in $\theta^\alpha$ and $\bar{\theta}^\alpha$, subject to the complete set of nilpotency and holomorphicity consistency conditions of the pure spinor BRST charge derived in Ref.~\cite{GrassiTamassia}. The central block superfields $A_{\mu\nu}$, $\bar{E}_\mu{}^\beta$, $E^\alpha{}_\nu$, and $P^{\alpha\beta}$ are referred to as physical superfields because their lowest ($\theta=\bar{\theta}=0$) components describe the massless NS-NS metric perturbation and Kalb-Ramond field, the NS-R and R-NS Rarita-Schwinger gravitini, and the R-R bispinor field strength, respectively. The entries in the first row and first column of (\ref{eq:AMN_general}) are auxiliary superfields that can be expressed in terms of the physical superfields, while $\Omega_{\mu,\rho\sigma}$ ($\Omega_{\kappa\lambda,\nu}$), $C^\alpha{}_{\rho\sigma}$ ($\bar{C}^\beta{}_{\kappa\lambda}$), and $S_{\kappa\lambda,\rho\sigma}$ represent curvatures (field strengths) of the physical superfields.

\subsection{Choice of background fields and consistency conditions}

In Refs.~\cite{NikolicObricSazdovic2022,ObricNikolic2022General,NikolicObric2022Combined}, the pure spinor type II superstring was studied in a background where all physical fields were constant except for the RR field strength $P^{\alpha\beta} = \frac{2}{\kappa}(f^{\alpha\beta} + C_\rho^{\alpha\beta} x^\rho)$, which was assumed to depend linearly on the bosonic coordinates $x^\mu$. That choice was motivated by the conjecture of Refs.~\cite{deBoerGrassiVanNieuwenhuizen,GrassiTamassia} suggesting that an $x^\mu$-linear RR flux might render the fermionic coordinates non-anticommutative with a non-anticommutativity tensor proportional to $x^\mu$; however, explicit combined T-dualization in Ref.~\cite{NikolicObric2022Combined} demonstrated that such a background leaves the fermionic T-dual coordinates mutually anticommutative.

In the present article, we instead consider Rarita-Schwinger background superfields $E^\alpha{}_\mu$ and $\bar{E}_\mu{}^\alpha$ that depend linearly on the fermionic coordinates $\bar{\theta}^\alpha$ and $\theta^\alpha$ in full accordance with the supergravity consistency conditions \cite{GrassiTamassia}. All remaining physical superfields are taken to be nonzero constants (with constant dilaton $\Phi$ absorbed into the RR flux $f^{\alpha\beta}$, as our analysis is classical), while all auxiliary superfields and higher curvature superfields are set to zero:
\begin{equation}\label{eq:nasaAmat}
A_{MN} = \begin{bmatrix}
0 & 0 & 0 & 0 \\
0 & \kappa\left(\frac{1}{2}g_{\mu\nu} + B_{\mu\nu}\right) & \bar{E}_\mu{}^\beta(\theta) & 0\\
0 & -E^\alpha{}_\nu(\bar{\theta}) & \frac{2}{\kappa}f^{\alpha\beta} & 0\\
0 & 0 & 0 & 0
\end{bmatrix},
\end{equation}
where $g_{\mu\nu}$ is a constant symmetric metric perturbation, $B_{\mu\nu} = -B_{\nu\mu}$ is a constant antisymmetric Kalb-Ramond tensor, $f^{\alpha\beta} = -f^{\beta\alpha}$ is a constant invertible antisymmetric RR bispinor matrix, and the Rarita-Schwinger superfields take the form
\begin{equation}\label{eq:EbarE}
\bar{E}_\mu{}^\alpha(\theta) = \bar{\Psi}_\mu{}^\alpha + (\Gamma_\mu \theta)_\gamma f^{\gamma\alpha}\, , \qquad E^\alpha{}_\mu(\bar{\theta}) = \Psi^\alpha{}_\mu + (\Gamma_\mu \bar{\theta})_\gamma f^{\alpha\gamma}\, ,
\end{equation}
with constant Grassmann-odd gravitino components $\bar{\Psi}_\mu{}^\alpha$ and $\Psi^\alpha{}_\mu$, and $(\Gamma_\mu\theta)_\gamma \equiv (\Gamma_\mu)_{\gamma\delta}\theta^\delta$. Because $f^{\alpha\beta}$ is antisymmetric, its matrix inverse $(f^{-1})_{\alpha\beta}$ is likewise antisymmetric, $(f^{-1})_{\alpha\beta} = -(f^{-1})_{\beta\alpha}$, and satisfies the standard matrix inverse relations
\begin{equation}\label{eq:finv_props}
f^{\gamma\beta}(f^{-1})_{\beta\alpha} = \delta^\gamma_\alpha\, , \quad (f^{-1})_{\beta\alpha}f^{\alpha\gamma} = \delta_\beta^\gamma\, , \quad (f^{-1})_{\alpha\beta}f^{\alpha\gamma} = -\delta_\beta^\gamma\, , \quad f^{\gamma\beta}(f^{-1})_{\alpha\beta} = -\delta^\gamma_\alpha\, .
\end{equation}

Evaluating the complete set of pure spinor supergravity consistency conditions of Ref.~\cite{GrassiTamassia} for the supermatrix ansatz (\ref{eq:nasaAmat}) yields the system
\begin{equation}\label{eq:gammapi}
(\Gamma^\mu)_{\alpha\beta} \Pi_{+\mu\nu} = (\Gamma^\nu)_{\alpha\beta} \Pi_{+\mu\nu} = 0 \qquad \Big(\text{for the perturbation in } \Pi_{+\mu\nu} = B_{\mu\nu} + \frac{1}{2}G_{\mu\nu}\Big),
\end{equation}
\begin{equation}\label{eq:gamamiemi}
(\Gamma^\mu)_{\alpha\beta} \bar{E}_\mu{}^\gamma = 0\, , \qquad (\Gamma^\mu)_{\alpha\beta} E^\gamma{}_\mu = 0\, ,
\end{equation}
\begin{equation}\label{eq:gamamieni}
(\Gamma_\mu)_{\alpha\beta} E^\beta{}_\nu = 0\, , \qquad (\Gamma_\mu)_{\alpha\beta} \bar{E}_\nu{}^\beta = 0\, ,
\end{equation}
\begin{equation}\label{eq:DEzero}
D_\alpha E^\beta{}_\mu = 0\, , \qquad \bar{D}_\alpha \bar{E}_\mu{}^\beta = 0\, ,
\end{equation}
\begin{equation}\label{eq:barDbarE}
D_\alpha \bar{E}_\mu{}^\beta - (\Gamma_\mu)_{\alpha\gamma} f^{\gamma\beta} = 0\, , \qquad \bar{D}_\alpha E^\beta{}_\mu - (\Gamma_\mu)_{\alpha\gamma} f^{\beta\gamma} = 0\, ,
\end{equation}
where $G_{\mu\nu} = \eta_{\mu\nu} + g_{\mu\nu}$ is the full constant target-space metric and the supercovariant derivatives read
\begin{equation}\label{eq:supercov_D}
D_\alpha \equiv \frac{\partial}{\partial \theta^\alpha} + \frac{1}{2}(\Gamma_\mu \theta)_\alpha \frac{\partial}{\partial x^\mu}\, , \qquad \bar{D}_\alpha \equiv \frac{\partial}{\partial \bar{\theta}^\alpha} + \frac{1}{2}(\Gamma_\mu \bar{\theta})_\alpha \frac{\partial}{\partial x^\mu}\, .
\end{equation}

Let us examine the implications of Eqs.~(\ref{eq:gamamieni})--(\ref{eq:barDbarE}) for the linear Rarita-Schwinger fields (\ref{eq:EbarE}). Since $\bar{E}_\mu{}^\beta(\theta)$ is independent of $(x^\nu,\bar{\theta}^\alpha)$ and $E^\beta{}_\mu(\bar{\theta})$ is independent of $(x^\nu,\theta^\alpha)$, the chirality constraints (\ref{eq:DEzero}) are identically satisfied. Substituting (\ref{eq:EbarE}) into (\ref{eq:barDbarE}) yields
\begin{equation}\label{eq:gamma_sym_check}
(\Gamma_\mu)_{\gamma\alpha} f^{\gamma\beta} - (\Gamma_\mu)_{\alpha\gamma} f^{\gamma\beta} = 0\, , \qquad (\Gamma_\mu)_{\gamma\alpha} f^{\beta\gamma} - (\Gamma_\mu)_{\alpha\gamma} f^{\beta\gamma} = 0\, ,
\end{equation}
which, for invertible $f^{\alpha\beta}$, requires the ten-dimensional chirally projected gamma matrices to be symmetric:
\begin{equation}\label{eq:gamma_sym}
(\Gamma_\mu)_{\alpha\beta} = (\Gamma_\mu)_{\beta\alpha}\, .
\end{equation}
In $D=10$ dimensions, Majorana-Weyl spinors admit a symmetric representation of the chiral gamma matrices $(\Gamma_\mu)_{\alpha\beta}$ (and $(\Gamma^\mu)^{\alpha\beta}$), so (\ref{eq:gamma_sym}) and (\ref{eq:barDbarE}) are completely natural and free of contradiction. Furthermore, demanding that the gamma-tracelessness conditions (\ref{eq:gamamieni}) hold identically for all $\theta^\alpha$ and $\bar{\theta}^\alpha$ upon inserting (\ref{eq:EbarE}),
\begin{align}\label{eq:consist_expand}
(\Gamma_\mu)_{\alpha\beta} E^\beta{}_\nu(\bar{\theta}) &= (\Gamma_\mu)_{\alpha\beta} \Psi^\beta{}_\nu + (\Gamma_\mu)_{\alpha\beta} f^{\beta\gamma} (\Gamma_\nu)_{\gamma\delta} \bar{\theta}^\delta = 0\, , \nonumber\\
(\Gamma_\mu)_{\alpha\beta} \bar{E}_\nu{}^\beta(\theta) &= (\Gamma_\mu)_{\alpha\beta} \bar{\Psi}_\nu{}^\beta - (\Gamma_\mu)_{\alpha\beta} f^{\beta\gamma} (\Gamma_\nu)_{\gamma\delta} \theta^\delta = 0\, ,
\end{align}
where we used $f^{\gamma\beta} = -f^{\beta\alpha}\delta^\alpha_\alpha = -f^{\beta\gamma}$ and (\ref{eq:gamma_sym}), implies that both the constant and the $\theta,\bar{\theta}$-linear coefficients vanish separately:
\begin{equation}\label{eq:consist_components}
(\Gamma_\mu)_{\alpha\beta} \Psi^\beta{}_\nu = 0\, , \qquad (\Gamma_\mu)_{\alpha\beta} \bar{\Psi}_\nu{}^\beta = 0\, , \qquad (\Gamma_\mu)_{\alpha\beta} f^{\beta\gamma} (\Gamma_\nu)_{\gamma\delta} = 0\, .
\end{equation}
These three algebraic identities follow directly from (\ref{eq:gamamieni}) and (\ref{eq:EbarE}) and will play an essential role in simplifying all subsequent T-dualization derivations.

Let us now construct the explicit form of the sigma-model action (\ref{eq:dejstvo}) by evaluating $V_{SG}$ term by term with (\ref{eq:nasaAmat}). Combining the flat bosonic kinetic term of $S_0$ with the $(2,2)$ entry of $V_{SG}$, we encounter
\begin{equation}\label{eq:term1_raw}
\Pi_+^\mu \Pi_{+\mu\nu} \Pi_-^\nu = \left(\partial_+ x^\mu + \frac{1}{2}\theta^\alpha (\Gamma^\mu)_{\alpha\beta}\partial_+\theta^\beta\right) \Pi_{+\mu\nu} \left(\partial_- x^\nu + \frac{1}{2}\bar{\theta}^\gamma (\Gamma^\nu)_{\gamma\delta}\partial_-\bar{\theta}^\delta\right),
\end{equation}
which, using (\ref{eq:gammapi}) and neglecting higher-order non-linear terms in $\theta^\alpha,\bar{\theta}^\alpha$ in $\Pi_\pm^\mu$ as in Refs.~\cite{NikolicObricSazdovic2022,NikolicObric2022Combined}, reduces to the standard bosonic sigma-model coupling
\begin{equation}\label{eq:term1_red}
\partial_+ x^\mu \Pi_{+\mu\nu} \partial_- x^\nu\, ,
\end{equation}
where we have introduced the background tensors
\begin{equation}\label{eq:Pi_pm_def}
\Pi_{\pm\mu\nu} = B_{\mu\nu} \pm \frac{1}{2} G_{\mu\nu}\, , \qquad G_{\mu\nu} = \eta_{\mu\nu} + g_{\mu\nu}\, .
\end{equation}
Next, the $(2,3)$ and $(3,2)$ entries of $V_{SG}$ produce the Rarita-Schwinger couplings
\begin{equation}\label{eq:term23_raw}
\Pi_+^\mu \bar{E}_\mu{}^\alpha(\theta) \bar{d}_\alpha\, , \qquad -d_\alpha E^\alpha{}_\nu(\bar{\theta}) \Pi_-^\nu\, .
\end{equation}
Using (\ref{eq:pi+-}), (\ref{eq:dalfa}) together with the consistency conditions (\ref{eq:gamamiemi}) and (\ref{eq:gamamieni}) (and dropping quartic/higher-order spinor terms), these reduce cleanly to
\begin{equation}\label{eq:term23_red}
\partial_+ x^\mu \bar{E}_\mu{}^\alpha(\theta) \bar{\pi}_\alpha\, , \qquad -\pi_\alpha E^\alpha{}_\nu(\bar{\theta}) \partial_- x^\nu\, .
\end{equation}
Finally, in the $(3,3)$ RR coupling $\frac{2}{\kappa} d_\alpha f^{\alpha\beta} \bar{d}_\beta$, neglecting non-linear spinor contributions in $d_\alpha$ and $\bar{d}_\beta$ as in Refs.~\cite{NikolicObricSazdovic2022,NikolicObric2022Combined,DedicNikolicObric2026}, we take
\begin{equation}\label{eq:d_to_pi}
d_\alpha \rightarrow \pi_\alpha\, , \qquad \bar{d}_\alpha \rightarrow \bar{\pi}_\alpha\, .
\end{equation}
Since the pure spinor Lorentz currents $N_+^{\kappa\lambda}$ and $\bar{N}_-^{\rho\sigma}$ multiply zero entries in (\ref{eq:nasaAmat}), the pure spinor ghost actions $S_\lambda$ and $S_{\bar{\lambda}}$ decouple completely and will be omitted henceforth. Assembling all contributions, the working first-order action takes the form
\begin{align}\label{eq:S_first_order}
S = \int_{\Sigma} d^2\xi &\left[ \kappa \Pi_{+\mu\nu} \partial_+ x^\mu \partial_- x^\nu - \pi_\alpha \left( \partial_- \theta^\alpha + E^\alpha{}_\nu(\bar{\theta}) \partial_- x^\nu \right) \right. \nonumber\\
&\left. + \left( \partial_+ \bar{\theta}^\alpha + \partial_+ x^\mu \bar{E}_\mu{}^\alpha(\theta) \right) \bar{\pi}_\alpha + \frac{2}{\kappa} \pi_\alpha f^{\alpha\beta} \bar{\pi}_\beta \right].
\end{align}
Throughout the remainder of this paper, in full analogy with the diluted-flux approximation of Refs.~\cite{NikolicObricSazdovic2022,NikolicObric2022Combined,DedicNikolicObric2026}, we work within the \emph{linear-order approximation} in the $\theta^\alpha,\bar{\theta}^\alpha$-dependent parts of the background fields (\ref{eq:EbarE}), retaining all constant terms and all terms linear in the $\theta^\alpha,\bar{\theta}^\alpha$-dependent pieces while neglecting quadratic $\mathcal{O}(\theta\bar{\theta})$ and higher-order powers of the coordinate-dependent terms.

\subsection{Elimination of fermionic momenta and BRST gauge fixing}

In order to perform fermionic as well as bosonic T-dualization on an equal footing, it is advantageous to pass from the first-order action (\ref{eq:S_first_order}) to the second-order formalism \cite{NikolicSazdovic2019Advantage} by integrating out the auxiliary fermionic momenta $\pi_\alpha$ and $\bar{\pi}_\alpha$. Varying (\ref{eq:S_first_order}) with respect to $\pi_\alpha$ (left variation) and $\bar{\pi}_\beta$ (right variation), we obtain the equations of motion
\begin{align}
\frac{\delta_L S}{\delta \pi_\alpha} &= \frac{2}{\kappa} f^{\alpha\beta} \bar{\pi}_\beta - \left( \partial_- \theta^\alpha + E^\alpha{}_\nu(\bar{\theta}) \partial_- x^\nu \right) = 0\, , \label{eq:eom_pi_init}\\
\frac{\delta_R S}{\delta \bar{\pi}_\beta} &= \frac{2}{\kappa} \pi_\alpha f^{\alpha\beta} + \left( \partial_+ \bar{\theta}^\beta + \partial_+ x^\mu \bar{E}_\mu{}^\beta(\theta) \right) = 0\, . \label{eq:eom_barpi_init}
\end{align}
Multiplying (\ref{eq:eom_pi_init}) from the left and (\ref{eq:eom_barpi_init}) from the right by $(f^{-1})_{\beta\alpha}$ and using (\ref{eq:finv_props}), we solve for the fermionic momenta:
\begin{align}
\bar{\pi}_\beta &= \frac{\kappa}{2} (f^{-1})_{\beta\alpha} \left( \partial_- \theta^\alpha + E^\alpha{}_\nu(\bar{\theta}) \partial_- x^\nu \right), \label{eq:barpi_sol}\\
\pi_\alpha &= -\frac{\kappa}{2} \left( \partial_+ \bar{\theta}^\beta + \partial_+ x^\mu \bar{E}_\mu{}^\beta(\theta) \right) (f^{-1})_{\beta\alpha}\, . \label{eq:pi_sol}
\end{align}
Substituting (\ref{eq:barpi_sol}) and (\ref{eq:pi_sol}) back into (\ref{eq:S_first_order}), two of the three resulting fermionic bilinear terms cancel via $(f^{-1})_{\beta\alpha}f^{\alpha\beta_1}(f^{-1})_{\beta_1\alpha_1} = (f^{-1})_{\beta\alpha_1}$, yielding the second-order action
\begin{align}\label{eq:S_second_order_no_gf}
S = \kappa \int_{\Sigma} d^2\xi &\left[ \Pi_{+\mu\nu} \partial_+ x^\mu \partial_- x^\nu \right. \nonumber\\
&\left. + \frac{1}{2} \left( \partial_+ \bar{\theta}^\beta + \partial_+ x^\mu \bar{E}_\mu{}^\beta(\theta) \right) (f^{-1})_{\beta\alpha} \left( \partial_- \theta^\alpha + E^\alpha{}_\nu(\bar{\theta}) \partial_- x^\nu \right) \right].
\end{align}

Let us immediately simplify the contractions appearing in (\ref{eq:S_second_order_no_gf}) using (\ref{eq:EbarE}), (\ref{eq:finv_props}), (\ref{eq:gamma_sym}), and the consistency conditions (\ref{eq:consist_components}). First, contracting $\bar{E}_\mu{}^\beta(\theta)$ and $E^\alpha{}_\nu(\bar{\theta})$ with $(f^{-1})_{\beta\alpha}$ gives
\begin{align}
\bar{E}_\mu{}^\beta(\theta) (f^{-1})_{\beta\alpha} &= \bar{\Psi}_\mu{}^\beta (f^{-1})_{\beta\alpha} + (\Gamma_\mu \theta)_\gamma f^{\gamma\beta} (f^{-1})_{\beta\alpha} = \bar{\Psi}_\mu{}^\beta (f^{-1})_{\beta\alpha} + (\Gamma_\mu \theta)_\alpha\, , \label{eq:barE_finv}\\
(f^{-1})_{\beta\alpha} E^\alpha{}_\nu(\bar{\theta}) &= (f^{-1})_{\beta\alpha} \Psi^\alpha{}_\nu + (f^{-1})_{\beta\alpha} f^{\alpha\gamma} (\Gamma_\nu \bar{\theta})_\gamma = (f^{-1})_{\beta\alpha} \Psi^\alpha{}_\nu + (\Gamma_\nu \bar{\theta})_\beta\, . \label{eq:finv_E}
\end{align}
Second, the induced bosonic coupling $\bar{E}_\mu{}^\beta(\theta)(f^{-1})_{\beta\alpha}E^\alpha{}_\nu(\bar{\theta})$ reduces \emph{exact}ly to a constant tensor:
\begin{align}\label{eq:barE_finv_E_const}
\bar{E}_\mu{}^\beta(\theta) (f^{-1})_{\beta\alpha} E^\alpha{}_\nu(\bar{\theta}) &= \bar{\Psi}_\mu{}^\beta (f^{-1})_{\beta\alpha} \Psi^\alpha{}_\nu + \bar{\Psi}_\mu{}^\beta (\Gamma_\nu \bar{\theta})_\beta + (\Gamma_\mu \theta)_\alpha \Psi^\alpha{}_\nu \nonumber\\
&\quad + \theta^\gamma (\Gamma_\mu)_{\gamma\beta} f^{\beta\delta} (\Gamma_\nu)_{\delta\sigma} \bar{\theta}^\sigma = \bar{\Psi}_\mu{}^\beta (f^{-1})_{\beta\alpha} \Psi^\alpha{}_\nu\, ,
\end{align}
because every $\theta$- and $\bar{\theta}$-dependent cross term vanishes identically by (\ref{eq:consist_components})! Defining the constant improved NS-NS tensor
\begin{equation}\label{eq:breve_Pi_def}
\breve{\Pi}_{\pm\mu\nu} \equiv \Pi_{\pm\mu\nu} + \frac{1}{2} \bar{\Psi}_\mu{}^\beta (f^{-1})_{\beta\alpha} \Psi^\alpha{}_\nu = \breve{B}_{\mu\nu} \pm \frac{1}{2} G_{\mu\nu}\, ,
\end{equation}
the expanded form of (\ref{eq:S_second_order_no_gf}) reads
\begin{align}\label{eq:S_expanded_no_gf}
S = \kappa \int_{\Sigma} d^2\xi &\left[ \breve{\Pi}_{+\mu\nu} \partial_+ x^\mu \partial_- x^\nu + \frac{1}{2} \partial_+ \bar{\theta}^\alpha (f^{-1})_{\alpha\beta} \partial_- \theta^\beta \right. \nonumber\\
&\left. + \frac{1}{2} \partial_+ \bar{\theta}^\alpha \left( (f^{-1})_{\alpha\beta} \Psi^\beta{}_\nu + (\Gamma_\nu \bar{\theta})_\alpha \right) \partial_- x^\nu \right. \nonumber\\
&\left. + \frac{1}{2} \partial_+ x^\mu \left( \bar{\Psi}_\mu{}^\alpha (f^{-1})_{\alpha\beta} + (\Gamma_\mu \theta)_\beta \right) \partial_- \theta^\beta \right].
\end{align}

Before fermionic T-dualization can be applied, we observe that the second-order action (\ref{eq:S_second_order_no_gf}) contains no worldsheet derivatives $\partial_+ \theta^\alpha$ or $\partial_- \bar{\theta}^\alpha$. In the constant-field limit (and up to the coordinate-dependent deformation), this absence reflects the chiral local fermionic shift symmetry \cite{NikolicSazdovic2017Fermionic,NikolicObric2022Combined,DedicNikolicObric2026}
\begin{equation}\label{eq:local_ferm_sym}
\delta \theta^\alpha = \epsilon^\alpha(\xi^+)\, , \qquad \delta \bar{\theta}^\alpha = \bar{\epsilon}^\alpha(\xi^-)\, ,
\end{equation}
which renders the kinetic operator for $(\theta^\alpha,\bar{\theta}^\alpha)$ degenerate upon localizing global fermionic shifts. Following Refs.~\cite{NikolicSazdovic2017Fermionic,NikolicObric2022Combined,DedicNikolicObric2026}, we fix this gauge symmetry within the BRST formalism by promoting the local Grassmann-odd parameters $\epsilon^\alpha,\bar{\epsilon}^\alpha$ to Grassmann-even Faddeev-Popov ghost fields $c^\alpha(\xi^+),\bar{c}^\alpha(\xi^-)$ associated with a Grassmann-odd nilpotent BRST operator $s$ ($s^2=0$, $s(FG) = (sF)G + (-1)^{|F|}F(sG)$):
\begin{equation}\label{eq:BRST_theta}
s \theta^\alpha = c^\alpha(\xi^+)\, , \qquad s \bar{\theta}^\alpha = \bar{c}^\alpha(\xi^-)\, .
\end{equation}
Introducing the Grassmann-even antighosts $C_\alpha,\bar{C}_\alpha$ ($|C_\alpha|=|\bar{C}_\alpha|=0$) and Grassmann-odd Nakanishi-Lautrup auxiliary fields $b_{+\alpha},\bar{b}_{-\alpha}$ ($|b_{+\alpha}|=|\bar{b}_{-\alpha}|=1$) transforming as
\begin{equation}\label{eq:BRST_antighost}
s C_\alpha = -b_{+\alpha}\, , \qquad s \bar{C}_\alpha = \bar{b}_{-\alpha}\, , \qquad s b_{+\alpha} = 0\, , \qquad s \bar{b}_{-\alpha} = 0\, ,
\end{equation}
we choose the gauge fermion \cite{NikolicSazdovic2017Fermionic}
\begin{equation}\label{eq:gauge_fermion}
\Psi = \frac{\kappa}{2} \int_{\Sigma} d^2\xi \left[ \bar{C}_\alpha \left( \partial_+ \theta^\alpha + \frac{1}{2} \alpha^{\alpha\beta} b_{+\beta} \right) + \left( \partial_- \bar{\theta}^\alpha + \frac{1}{2} \bar{b}_{-\beta} \alpha^{\beta\alpha} \right) C_\alpha \right],
\end{equation}
where $\alpha^{\alpha\beta}$ is an arbitrary constant invertible $16\times 16$ gauge-fixing matrix (we keep $\alpha^{\alpha\beta}$ general, maintaining a strict distinction between $\alpha^{\alpha\beta}$ and $(\alpha^T)^{\alpha\beta} = \alpha^{\beta\alpha}$ throughout). Acting with the BRST operator $s$ on $\Psi$ via the graded Leibniz rule yields $s\Psi = S_{gf} + S_{FP}$, with
\begin{align}
S_{gf} &= \frac{\kappa}{2} \int_{\Sigma} d^2\xi \left[ \bar{b}_{-\alpha} \partial_+ \theta^\alpha + \partial_- \bar{\theta}^\alpha b_{+\alpha} + \bar{b}_{-\alpha} \alpha^{\alpha\beta} b_{+\beta} \right], \label{eq:Sgf_NL}\\
S_{FP} &= \frac{\kappa}{2} \int_{\Sigma} d^2\xi \left[ \bar{C}_\alpha \partial_+ c^\alpha + (\partial_- \bar{c}^\alpha) C_\alpha \right]. \label{eq:SFP}
\end{align}
The Faddeev-Popov ghost action $S_{FP}$ is completely decoupled from the target-space coordinates and will henceforth be omitted. Varying $S_{gf}$ with respect to the Nakanishi-Lautrup auxiliary fields $\bar{b}_{-\alpha}$ and $b_{+\beta}$ yields
\begin{equation}\label{eq:NL_sol}
\bar{b}_{-\alpha} = -\partial_- \bar{\theta}^\beta (\alpha^{-1})_{\beta\alpha}\, , \qquad b_{+\alpha} = -(\alpha^{-1})_{\alpha\beta} \partial_+ \theta^\beta\, ,
\end{equation}
where $\alpha^{\gamma\beta}(\alpha^{-1})_{\beta\alpha} = \delta^\gamma_\alpha$ and $(\alpha^{-1})_{\beta\alpha}\alpha^{\alpha\gamma} = \delta_\beta^\gamma$. Substituting (\ref{eq:NL_sol}) back into (\ref{eq:Sgf_NL}), we obtain the BRST gauge-fixing action
\begin{equation}\label{eq:Sgf_final}
S_{gf} = -\frac{\kappa}{2} \int_{\Sigma} d^2\xi \, \partial_- \bar{\theta}^\alpha (\alpha^{-1})_{\alpha\beta} \partial_+ \theta^\beta\, .
\end{equation}
Adding (\ref{eq:Sgf_final}) to (\ref{eq:S_second_order_no_gf}) produces the complete gauge-fixed second-order starting action
\begin{align}\label{eq:S_starting_gf}
S = \kappa \int_{\Sigma} d^2\xi &\left[ \Pi_{+\mu\nu} \partial_+ x^\mu \partial_- x^\nu + \frac{1}{2} \left( \partial_+ \bar{\theta}^\beta + \partial_+ x^\mu \bar{E}_\mu{}^\beta(\theta) \right) (f^{-1})_{\beta\alpha} \left( \partial_- \theta^\alpha + E^\alpha{}_\nu(\bar{\theta}) \partial_- x^\nu \right) \right. \nonumber\\
&\left. - \frac{1}{2} \partial_- \bar{\theta}^\alpha (\alpha^{-1})_{\alpha\beta} \partial_+ \theta^\beta \right].
\end{align}

\section{Path 1: Bosonic followed by fermionic T-dualization (\texorpdfstring{$S \to {}^b S \to {}^{bf} S$}{S -> bS -> bfS})}
\label{sec:path1}

In this section we perform sequential T-dualization along the first path: we first dualize along all bosonic coordinates $x^\mu$ to obtain the bosonic T-dual action ${}^b S$, transition to the BRST gauge-fixed second-order formulation, and subsequently apply the five-step generalized Buscher fermionic T-dualization along all fermionic coordinates $\theta^\alpha$ and $\bar{\theta}^\alpha$ to arrive at the fully T-dualized action ${}^{bf} S$.

\subsection{Bosonic T-dualization and second-order gauge-fixed action \texorpdfstring{${}^b S$}{bS}}

Let us begin with the bosonic T-dualization of the action (\ref{eq:S_first_order}) along all bosonic directions $x^\mu$. Because the background fields in (\ref{eq:S_first_order}) depend only on $\theta^\alpha$ and $\bar{\theta}^\alpha$ and not on $x^\mu$, the action possesses an exact global shift isometry $x^\mu \to x^\mu + a^\mu$. Following the standard Buscher procedure \cite{Buscher1,Buscher2,NikolicSazdovic2010}, we localize this symmetry by replacing the worldsheet partial derivatives $\partial_\pm x^\mu$ with covariant derivatives
\begin{equation}\label{eq:Dpm_x}
\partial_\pm x^\mu \to D_\pm x^\mu = \partial_\pm x^\mu + v_\pm^\mu\, ,
\end{equation}
where $v_\pm^\mu$ are worldsheet gauge fields, and add the Lagrange multiplier term
\begin{equation}\label{eq:Sadd_bos_1}
S_{add,b} = \frac{\kappa}{2} \int_{\Sigma} d^2\xi \, y_\mu (\partial_+ v_-^\mu - \partial_- v_+^\mu) = \frac{\kappa}{2} \int_{\Sigma} d^2\xi \, (v_+^\mu \partial_- y_\mu - v_-^\mu \partial_+ y_\mu)\, ,
\end{equation}
where $y_\mu$ are bosonic Lagrange multipliers enforcing the vanishing of the field strength $F_{+-}^\mu = \partial_+ v_-^\mu - \partial_- v_+^\mu = 0$. Fixing the local shift symmetry via the gauge condition $x^\mu = \text{const}$ (so that $D_\pm x^\mu = v_\pm^\mu$), the gauge-fixed auxiliary action reads
\begin{align}\label{eq:TdualS_aux}
S_{aux,b} = \int_{\Sigma} d^2\xi &\left[ \kappa v_+^\mu \Pi_{+\mu\nu} v_-^\nu - \pi_\alpha \left( \partial_- \theta^\alpha + E^\alpha{}_\nu(\bar{\theta}) v_-^\nu \right) + \left( \partial_+ \bar{\theta}^\alpha + v_+^\mu \bar{E}_\mu{}^\alpha(\theta) \right) \bar{\pi}_\alpha \right. \nonumber\\
&\left. + \frac{2}{\kappa} \pi_\alpha f^{\alpha\beta} \bar{\pi}_\beta + \frac{\kappa}{2} y_\mu (\partial_+ v_-^\mu - \partial_- v_+^\mu) \right].
\end{align}

Varying (\ref{eq:TdualS_aux}) with respect to the Lagrange multipliers $y_\mu$ gives $\partial_+ v_-^\mu - \partial_- v_+^\mu = 0 \Rightarrow v_\pm^\mu = \partial_\pm x^\mu$, which recovers (\ref{eq:S_first_order}). On the other hand, varying (\ref{eq:TdualS_aux}) with respect to the gauge fields $v_+^\mu$ and $v_-^\nu$ produces
\begin{align}
\kappa \Pi_{+\mu\nu} v_-^\nu + \bar{E}_\mu{}^\alpha(\theta) \bar{\pi}_\alpha + \frac{\kappa}{2} \partial_- y_\mu &= 0\, , \label{eq:eom_vp1}\\
\kappa v_+^\mu \Pi_{+\mu\nu} - \pi_\alpha E^\alpha{}_\nu(\bar{\theta}) - \frac{\kappa}{2} \partial_+ y_\nu &= 0\, . \label{eq:eom_vm1}
\end{align}
To invert these relations, we introduce the tensor $\Theta_\mp^{\mu\nu}$ inverse to $\Pi_{\pm\mu\nu}$:
\begin{equation}\label{eq:Theta_def}
\Theta_\mp^{\mu\nu} \Pi_{\pm\nu\rho} = \delta^\mu_\rho\, , \qquad \Pi_{\pm\rho\nu} \Theta_\mp^{\nu\mu} = \delta_\rho^\mu\, ,
\end{equation}
which can be expressed in terms of the open-string effective metric $G_{E\mu\nu}$ as
\begin{equation}\label{eq:Theta_GE}
\Theta_\mp^{\mu\nu} = -4 (G_E^{-1} \Pi_\mp G^{-1})^{\mu\nu} = -4 G_E^{\mu\rho} B_{\rho\sigma} G^{\sigma\nu} \pm 2 G_E^{\mu\nu}\, , \qquad G_{E\mu\nu} \equiv G_{\mu\nu} - 4 (B G^{-1} B)_{\mu\nu}\, ,
\end{equation}
with $\Theta_-^{\nu\mu} = -\Theta_+^{\mu\nu}$. Solving (\ref{eq:eom_vp1}) and (\ref{eq:eom_vm1}) for $v_\pm^\mu$ gives
\begin{align}
v_-^\mu &= -\frac{1}{2} \Theta_-^{\mu\nu} \partial_- y_\nu - \frac{1}{\kappa} \Theta_-^{\mu\nu} \bar{E}_\nu{}^\alpha(\theta) \bar{\pi}_\alpha\, , \label{eq:v-}\\
v_+^\mu &= \frac{1}{2} \partial_+ y_\nu \Theta_-^{\nu\mu} + \frac{1}{\kappa} \pi_\alpha E^\alpha{}_\nu(\bar{\theta}) \Theta_-^{\nu\mu}\, . \label{eq:v+}
\end{align}
Combining (\ref{eq:v-})--(\ref{eq:v+}) with $v_\pm^\mu = \partial_\pm x^\mu$ yields the first-order bosonic T-dual transformation laws
\begin{align}
\partial_- x^\mu &\cong -\frac{1}{2} \Theta_-^{\mu\nu} \partial_- y_\nu - \frac{1}{\kappa} \Theta_-^{\mu\nu} \bar{E}_\nu{}^\alpha(\theta) \bar{\pi}_\alpha\, , \label{eq:tdual-}\\
\partial_+ x^\mu &\cong \frac{1}{2} \partial_+ y_\nu \Theta_-^{\nu\mu} + \frac{1}{\kappa} \pi_\alpha E^\alpha{}_\nu(\bar{\theta}) \Theta_-^{\nu\mu}\, . \label{eq:tdual+}
\end{align}
Substituting (\ref{eq:v-}) and (\ref{eq:v+}) back into (\ref{eq:TdualS_aux}), we obtain the first-order bosonic T-dual action
\begin{align}\label{eq:bS_first_order}
{}^b S^{(1)} = \int_{\Sigma} d^2\xi &\left[ \frac{\kappa}{4} \partial_+ y_\mu \Theta_-^{\mu\nu} \partial_- y_\nu - \pi_\alpha \left( \partial_- \theta^\alpha - \frac{1}{2} E^\alpha{}_\rho(\bar{\theta}) \Theta_-^{\rho\mu} \partial_- y_\mu \right) \right. \nonumber\\
&\left. + \left( \partial_+ \bar{\theta}^\alpha + \frac{1}{2} \partial_+ y_\mu \Theta_-^{\mu\nu} \bar{E}_\nu{}^\alpha(\theta) \right) \bar{\pi}_\alpha \right. \nonumber\\
&\left. + \frac{2}{\kappa} \pi_\alpha \left( f^{\alpha\beta} + \frac{1}{2} E^\alpha{}_\mu(\bar{\theta}) \Theta_-^{\mu\nu} \bar{E}_\nu{}^\beta(\theta) \right) \bar{\pi}_\beta \right],
\end{align}
where a left superscript ${}^b$ denotes quantities obtained after bosonic T-duality. Comparing (\ref{eq:bS_first_order}) with (\ref{eq:S_first_order}), we read off the bosonic T-dual background fields:
\begin{equation}\label{eq:bPi}
{}^b \Pi_+^{\mu\nu} = \frac{1}{4} \Theta_-^{\mu\nu}\, ,
\end{equation}
\begin{equation}\label{eq:bE_bbarE}
{}^b E^{\alpha\mu}(\bar{\theta}) = -\frac{1}{2} E^\alpha{}_\rho(\bar{\theta}) \Theta_-^{\rho\mu}\, , \qquad {}^b \bar{E}^{\mu\alpha}(\theta) = \frac{1}{2} \Theta_-^{\mu\rho} \bar{E}_\rho{}^\alpha(\theta)\, ,
\end{equation}
\begin{align}\label{eq:bF_def}
{}^b F^{\alpha\beta}(\theta,\bar{\theta}) &= f^{\alpha\beta} + \frac{1}{2} E^\alpha{}_\mu(\bar{\theta}) \Theta_-^{\mu\nu} \bar{E}_\nu{}^\beta(\theta) \nonumber\\
&= \bar{f}^{\alpha\beta} + \frac{1}{2} \Psi^\alpha{}_\mu \Theta_-^{\mu\nu} (\Gamma_\nu \theta)_\delta f^{\delta\beta} + \frac{1}{2} (\Gamma_\mu \bar{\theta})_\gamma f^{\alpha\gamma} \Theta_-^{\mu\nu} \bar{\Psi}_\nu{}^\beta + \mathcal{O}(\theta\bar{\theta})\, ,
\end{align}
where we have discarded the quadratic $\mathcal{O}(\theta\bar{\theta})$ contribution in the second line of (\ref{eq:bF_def}) in accordance with our linear-order approximation, and introduced the constant improved RR bispinor field
\begin{equation}\label{eq:barf_def}
\bar{f}^{\alpha\beta} \equiv f^{\alpha\beta} + \frac{1}{2} \Psi^\alpha{}_\mu \Theta_-^{\mu\nu} \bar{\Psi}_\nu{}^\beta\, .
\end{equation}
Notice that, because the starting background fields did not depend on $x^\mu$, the bosonic T-dual action ${}^b S^{(1)}$ is completely \emph{local}, while bosonic T-duality has transmitted linear $\theta,\bar{\theta}$-dependence from the Rarita-Schwinger fields into the dual RR field ${}^b F^{\alpha\beta}(\theta,\bar{\theta})$.

We now eliminate the fermionic momenta $\pi_\alpha$ and $\bar{\pi}_\alpha$ from (\ref{eq:bS_first_order}) in the same manner as in Subsection~2.3. Varying (\ref{eq:bS_first_order}) with respect to $\pi_\alpha$ and $\bar{\pi}_\beta$ yields
\begin{align}
\frac{\delta_L ({}^b S^{(1)})}{\delta \pi_\alpha} &= \frac{2}{\kappa} \, {}^b F^{\alpha\beta}(\theta,\bar{\theta}) \bar{\pi}_\beta - \left( \partial_- \theta^\alpha + {}^b E^{\alpha\mu}(\bar{\theta}) \partial_- y_\mu \right) = 0\, , \label{eq:eom_pi_dual}\\
\frac{\delta_R ({}^b S^{(1)})}{\delta \bar{\pi}_\beta} &= \frac{2}{\kappa} \pi_\alpha \, {}^b F^{\alpha\beta}(\theta,\bar{\theta}) + \left( \partial_+ \bar{\theta}^\beta + \partial_+ y_\mu \, {}^b \bar{E}^{\mu\beta}(\theta) \right) = 0\, , \label{eq:eom_barpi_dual}
\end{align}
whose solutions are
\begin{align}
\bar{\pi}_\beta &= \frac{\kappa}{2} \left({}^b F^{-1}(\theta,\bar{\theta})\right)_{\beta\alpha} \left( \partial_- \theta^\alpha - \frac{1}{2} E^\alpha{}_\rho(\bar{\theta}) \Theta_-^{\rho\mu} \partial_- y_\mu \right), \label{eq:barpi_dual_sol}\\
\pi_\alpha &= -\frac{\kappa}{2} \left( \partial_+ \bar{\theta}^\beta + \frac{1}{2} \partial_+ y_\mu \Theta_-^{\mu\nu} \bar{E}_\nu{}^\beta(\theta) \right) \left({}^b F^{-1}(\theta,\bar{\theta})\right)_{\beta\alpha}\, , \label{eq:pi_dual_sol}
\end{align}
where $({}^b F^{-1}(\theta,\bar{\theta}))_{\beta\alpha}$ denotes the matrix inverse of ${}^b F^{\alpha\gamma}(\theta,\bar{\theta})$, satisfying ${}^b F^{\gamma\beta}({}^b F^{-1})_{\beta\alpha} = \delta^\gamma_\alpha$ and $({}^b F^{-1})_{\beta\alpha}{}^b F^{\alpha\gamma} = \delta_\beta^\gamma$. Inserting (\ref{eq:barpi_dual_sol})--(\ref{eq:pi_dual_sol}) into (\ref{eq:bS_first_order}) and adding the BRST gauge-fixing action (\ref{eq:Sgf_final}) (required to fix the local chiral symmetry (\ref{eq:local_ferm_sym}) before performing fermionic T-dualization), we obtain the gauge-fixed second-order bosonic T-dual action
\begin{align}\label{eq:bS_second_order}
{}^b S = \kappa \int_{\Sigma} d^2\xi &\left[ \frac{1}{4} \partial_+ y_\mu \Theta_-^{\mu\nu} \partial_- y_\nu - \frac{1}{2} \partial_- \bar{\theta}^\alpha (\alpha^{-1})_{\alpha\beta} \partial_+ \theta^\beta \right. \nonumber\\
&\left. + \frac{1}{2} \left( \partial_+ \bar{\theta}^\beta + \partial_+ y_\mu \, {}^b \bar{E}^{\mu\beta}(\theta) \right) \left({}^b F^{-1}(\theta,\bar{\theta})\right)_{\beta\alpha} \left( \partial_- \theta^\alpha + {}^b E^{\alpha\nu}(\bar{\theta}) \partial_- y_\nu \right) \right].
\end{align}

Let us explicitly compute $({}^b F^{-1}(\theta,\bar{\theta}))_{\beta\alpha}$ and the composite couplings in (\ref{eq:bS_second_order}) to linear order in $\theta^\alpha,\bar{\theta}^\alpha$. Introducing $\breve{\Theta}_-^{\mu\nu}$ as the constant inverse of the improved tensor $\breve{\Pi}_{+\mu\nu}$ in (\ref{eq:breve_Pi_def}),
\begin{equation}\label{eq:breve_Theta_def}
\breve{\Theta}_-^{\mu\nu} \breve{\Pi}_{+\nu\rho} = \delta^\mu_\rho\, , \qquad \breve{\Pi}_{+\rho\nu} \breve{\Theta}_-^{\nu\mu} = \delta_\rho^\mu\, ,
\end{equation}
and $(\bar{f}^{-1})_{\beta\alpha}$ as the inverse of $\bar{f}^{\alpha\gamma}$ in (\ref{eq:barf_def}), the constant matrices $(f,\bar{f})$ and $(\Theta_-,\breve{\Theta}_-)$ obey the Sherman-Morrison-Woodbury identities (cf.~Ref.~\cite{NikolicObric2022Combined})
\begin{align}
(\bar{f}^{-1})_{\beta\alpha} &= (f^{-1})_{\beta\alpha} - \frac{1}{2} (f^{-1})_{\beta\gamma} \Psi^\gamma{}_\mu \breve{\Theta}_-^{\mu\nu} \bar{\Psi}_\nu{}^\delta (f^{-1})_{\delta\alpha}\, , \label{eq:woodbury_barf}\\
\breve{\Theta}_-^{\mu\nu} &= \Theta_-^{\mu\nu} - \frac{1}{2} \Theta_-^{\mu\rho} \bar{\Psi}_\rho{}^\beta (\bar{f}^{-1})_{\beta\alpha} \Psi^\alpha{}_\sigma \Theta_-^{\sigma\nu}\, , \label{eq:woodbury_breveTheta}\\
\Theta_-^{\mu\rho} \bar{\Psi}_\rho{}^\beta (\bar{f}^{-1})_{\beta\alpha} &= \breve{\Theta}_-^{\mu\rho} \bar{\Psi}_\rho{}^\beta (f^{-1})_{\beta\alpha}\, , \qquad (\bar{f}^{-1})_{\beta\alpha} \Psi^\alpha{}_\rho \Theta_-^{\rho\nu} = (f^{-1})_{\beta\alpha} \Psi^\alpha{}_\rho \breve{\Theta}_-^{\rho\nu}\, . \label{eq:woodbury_pushthrough}
\end{align}
Expanding $({}^b F^{-1}(\theta,\bar{\theta}))_{\beta\alpha}$ to first order in $\theta^\alpha,\bar{\theta}^\alpha$ via $({}^b F^{-1}) = \bar{f}^{-1} - \bar{f}^{-1}({}^b F - \bar{f})\bar{f}^{-1}$ and applying (\ref{eq:woodbury_barf})--(\ref{eq:woodbury_pushthrough}) together with the consistency conditions (\ref{eq:consist_components}) (which eliminate $(\Gamma_\nu\theta)_\sigma \Psi^\sigma{}_\rho = 0$ and $\bar{\Psi}_\rho{}^\sigma (\Gamma_\mu\bar{\theta})_\sigma = 0$), we obtain
\begin{equation}\label{eq:bFinv_linear}
\left({}^b F^{-1}(\theta,\bar{\theta})\right)_{\beta\alpha} = (\bar{f}^{-1})_{\beta\alpha} - \frac{1}{2} (f^{-1})_{\beta\gamma} \Psi^\gamma{}_\mu \breve{\Theta}_-^{\mu\nu} (\Gamma_\nu \theta)_\alpha - \frac{1}{2} (\Gamma_\mu \bar{\theta})_\beta \breve{\Theta}_-^{\mu\nu} \bar{\Psi}_\nu{}^\delta (f^{-1})_{\delta\alpha}\, .
\end{equation}
Similarly, contracting (\ref{eq:bFinv_linear}) with ${}^b\bar{E}^{\mu\beta}(\theta)$ and ${}^b E^{\alpha\nu}(\bar{\theta})$ to linear order in $\theta,\bar{\theta}$ and using (\ref{eq:consist_components}) yields the remarkably compact push-through identities
\begin{align}
{}^b \bar{E}^{\mu\beta}(\theta) \left({}^b F^{-1}(\theta,\bar{\theta})\right)_{\beta\alpha} &= \frac{1}{2} \breve{\Theta}_-^{\mu\rho} \bar{E}_\rho{}^\beta(\theta) (f^{-1})_{\beta\alpha} = \frac{1}{2} \breve{\Theta}_-^{\mu\rho} \left( \bar{\Psi}_\rho{}^\beta (f^{-1})_{\beta\alpha} + (\Gamma_\rho \theta)_\alpha \right), \label{eq:bbarE_bFinv}\\
\left({}^b F^{-1}(\theta,\bar{\theta})\right)_{\beta\alpha} {}^b E^{\alpha\nu}(\bar{\theta}) &= -\frac{1}{2} (f^{-1})_{\beta\alpha} E^\alpha{}_\rho(\bar{\theta}) \breve{\Theta}_-^{\rho\nu} = -\frac{1}{2} \left( (f^{-1})_{\beta\alpha} \Psi^\alpha{}_\rho + (\Gamma_\rho \bar{\theta})_\beta \right) \breve{\Theta}_-^{\rho\nu}\, , \label{eq:bFinv_bE}
\end{align}
while the induced $\partial_+ y_\mu \partial_- y_\nu$ term combines with $\frac{1}{4}\Theta_-^{\mu\nu}$ via (\ref{eq:barE_finv_E_const}) to give a purely constant coefficient:
\begin{equation}\label{eq:byy_coeff}
\frac{1}{4} \Theta_-^{\mu\nu} + \frac{1}{2} {}^b \bar{E}^{\mu\beta}(\theta) \left({}^b F^{-1}(\theta,\bar{\theta})\right)_{\beta\alpha} {}^b E^{\alpha\nu}(\bar{\theta}) = \frac{1}{4} \Theta_-^{\mu\nu} - \frac{1}{8} \breve{\Theta}_-^{\mu\rho} \bar{\Psi}_\rho{}^\beta (f^{-1})_{\beta\alpha} \Psi^\alpha{}_\sigma \Theta_-^{\sigma\nu} = \frac{1}{4} \breve{\Theta}_-^{\mu\nu}\, .
\end{equation}
Thus, in expanded form up to linear order in $\theta^\alpha,\bar{\theta}^\alpha$, the action (\ref{eq:bS_second_order}) reads
\begin{align}\label{eq:bS_expanded}
{}^b S = \kappa \int_{\Sigma} d^2\xi &\left[ \frac{1}{4} \breve{\Theta}_-^{\mu\nu} \partial_+ y_\mu \partial_- y_\nu + \frac{1}{2} \partial_+ \bar{\theta}^\beta \left({}^b F^{-1}(\theta,\bar{\theta})\right)_{\beta\alpha} \partial_- \theta^\alpha - \frac{1}{2} \partial_- \bar{\theta}^\alpha (\alpha^{-1})_{\alpha\beta} \partial_+ \theta^\beta \right. \nonumber\\
&\left. + \frac{1}{4} \partial_+ y_\mu \breve{\Theta}_-^{\mu\nu} \bar{E}_\nu{}^\beta(\theta) (f^{-1})_{\beta\alpha} \partial_- \theta^\alpha - \frac{1}{4} \partial_+ \bar{\theta}^\beta (f^{-1})_{\beta\alpha} E^\alpha{}_\mu(\bar{\theta}) \breve{\Theta}_-^{\mu\nu} \partial_- y_\nu \right].
\end{align}

\subsection{Generalized Buscher fermionic T-dualization of \texorpdfstring{${}^b S$}{bS}}

We now apply the five-step generalized Buscher T-dualization procedure \cite{DavidovicSazdovic2014,DavidovicSazdovic2015,NikolicObric2022Combined} to the action (\ref{eq:bS_second_order}) along all fermionic coordinates $\theta^\alpha$ and $\bar{\theta}^\alpha$. Because the background tensors ${}^b\bar{E}^{\mu\beta}(\theta)$, ${}^b E^{\alpha\nu}(\bar{\theta})$, and $({}^b F^{-1}(\theta,\bar{\theta}))_{\beta\alpha}$ depend explicitly on $\theta^\alpha$ and $\bar{\theta}^\alpha$, localizing the fermionic shift symmetry (within the worldsheet antisymmetrization prescription of Appendix~\ref{app:beta}, or equivalently constructing the translation-invariant auxiliary action \cite{DavidovicSazdovic2015}) requires introducing both fermionic worldsheet gauge fields and gauge-invariant fermionic coordinates:
\begin{enumerate}
\item Replace the worldsheet partial derivatives of $\theta^\alpha$ and $\bar{\theta}^\alpha$ with covariant derivatives:
\begin{equation}\label{eq:Dpm_theta_path1}
\partial_\pm \theta^\alpha \to D_\pm \theta^\alpha = \partial_\pm \theta^\alpha + u_\pm^\alpha\, , \qquad \partial_\pm \bar{\theta}^\alpha \to D_\pm \bar{\theta}^\alpha = \partial_\pm \bar{\theta}^\alpha + \bar{u}_\pm^\alpha\, ,
\end{equation}
where $u_\pm^\alpha$ and $\bar{u}_\pm^\alpha$ are Grassmann-odd worldsheet gauge fields.
\item Replace the undifferentiated coordinates $\theta^\alpha$ and $\bar{\theta}^\alpha$ inside the background fields by invariant fermionic coordinates constructed as line integrals along a path $P$ from a reference worldsheet point $\xi_0$ to $\xi$:
\begin{align}
\theta^\alpha_{inv} &= \int_P d\xi^m D_m \theta^\alpha = \theta^\alpha(\xi) - \theta^\alpha(\xi_0) + \Delta U^\alpha\, , \nonumber\\
\Delta U^\alpha &\equiv \int_P d\xi^m u_m^\alpha = \int_P \left( d\xi^+ u_+^\alpha + d\xi^- u_-^\alpha \right), \label{eq:theta_inv}\\
\bar{\theta}^\alpha_{inv} &= \int_P d\xi^m D_m \bar{\theta}^\alpha = \bar{\theta}^\alpha(\xi) - \bar{\theta}^\alpha(\xi_0) + \Delta \bar{U}^\alpha\, , \nonumber\\
\Delta \bar{U}^\alpha &\equiv \int_P d\xi^m \bar{u}_m^\alpha = \int_P \left( d\xi^+ \bar{u}_+^\alpha + d\xi^- \bar{u}_-^\alpha \right). \label{eq:bartheta_inv}
\end{align}
\item Eliminate the unphysical gauge-field degrees of freedom by adding the Lagrange multiplier term with Grassmann-odd dual coordinates $z_\alpha$ and $\bar{z}_\alpha$:
\begin{equation}\label{eq:Sadd_ferm}
S_{add,f} = \frac{\kappa}{2} \int_{\Sigma} d^2\xi \left[ \bar{z}_\alpha (\partial_+ u_-^\alpha - \partial_- u_+^\alpha) + (\partial_+ \bar{u}_-^\alpha - \partial_- \bar{u}_+^\alpha) z_\alpha \right].
\end{equation}
\item Fix the local fermionic shift gauge freedom by setting $\theta^\alpha(\xi) = \theta^\alpha(\xi_0)$ and $\bar{\theta}^\alpha(\xi) = \bar{\theta}^\alpha(\xi_0)$ (choosing $\theta^\alpha(\xi_0) = \bar{\theta}^\alpha(\xi_0) = 0$), which gives
\begin{equation}\label{eq:gf_subst_path1}
D_\pm \theta^\alpha \to u_\pm^\alpha\, , \qquad D_\pm \bar{\theta}^\alpha \to \bar{u}_\pm^\alpha\, , \qquad \theta^\alpha_{inv} \to \Delta U^\alpha\, , \qquad \bar{\theta}^\alpha_{inv} \to \Delta \bar{U}^\alpha\, .
\end{equation}
\end{enumerate}

Implementing these replacements in (\ref{eq:bS_second_order}) yields the gauge-fixed auxiliary action
\begin{align}\label{eq:bS_aux_f}
{}^b S_{aux,f} = \kappa \int_{\Sigma} d^2\xi &\left[ \frac{1}{4} \partial_+ y_\mu \Theta_-^{\mu\nu} \partial_- y_\nu - \frac{1}{2} \bar{u}_-^\alpha (\alpha^{-1})_{\alpha\beta} u_+^\beta + \frac{1}{2} \bar{z}_\alpha (\partial_+ u_-^\alpha - \partial_- u_+^\alpha) \right. \nonumber\\
&\left. + \frac{1}{2} (\partial_+ \bar{u}_-^\alpha - \partial_- \bar{u}_+^\alpha) z_\alpha + \frac{1}{2} \left( \bar{u}_+^\beta + \partial_+ y_\mu \, {}^b \bar{E}^{\mu\beta}(\Delta U) \right) \right. \nonumber\\
&\quad\left. \times \left({}^b F^{-1}(\Delta U,\Delta\bar{U})\right)_{\beta\alpha} \left( u_-^\alpha + {}^b E^{\alpha\nu}(\Delta\bar{U}) \partial_- y_\nu \right) \right].
\end{align}
As a consistency check, varying (\ref{eq:bS_aux_f}) with respect to the Lagrange multipliers $\bar{z}_\alpha$ and $z_\alpha$ gives
\begin{equation}\label{eq:LM_eom_f}
\partial_+ u_-^\alpha - \partial_- u_+^\alpha = 0 \;\Rightarrow\; u_\pm^\alpha = \partial_\pm \theta^\alpha\, , \qquad \partial_+ \bar{u}_-^\alpha - \partial_- \bar{u}_+^\alpha = 0 \;\Rightarrow\; \bar{u}_\pm^\alpha = \partial_\pm \bar{\theta}^\alpha\, ,
\end{equation}
whereupon $\Delta U^\alpha = \theta^\alpha(\xi) - \theta^\alpha(\xi_0)$ and $\Delta \bar{U}^\alpha = \bar{\theta}^\alpha(\xi) - \bar{\theta}^\alpha(\xi_0)$, salvaging the starting action (\ref{eq:bS_second_order}) (with $\theta^\alpha(\xi_0)=\bar{\theta}^\alpha(\xi_0)=0$).

To streamline the variation of (\ref{eq:bS_aux_f}) with respect to the fermionic gauge fields, we integrate (\ref{eq:Sadd_ferm}) by parts and introduce the composite Grassmann-odd currents (cf.~Ref.~\cite{NikolicObric2022Combined})
\begin{align}
Z_{-\beta}(\Delta U,\Delta\bar{U}) &\equiv \left({}^b F^{-1}(\Delta U,\Delta\bar{U})\right)_{\beta\alpha} {}^b E^{\alpha\nu}(\Delta\bar{U}) \partial_- y_\nu + \partial_- z_\beta \nonumber\\
&= -\frac{1}{2} (f^{-1})_{\beta\alpha} E^\alpha{}_\rho(\Delta\bar{U}) \breve{\Theta}_-^{\rho\nu} \partial_- y_\nu + \partial_- z_\beta\, , \label{eq:Zm_def}\\
\bar{Z}_{+\alpha}(\Delta U,\Delta\bar{U}) &\equiv \partial_+ y_\mu \, {}^b \bar{E}^{\mu\beta}(\Delta U) \left({}^b F^{-1}(\Delta U,\Delta\bar{U})\right)_{\beta\alpha} - \partial_+ \bar{z}_\alpha \nonumber\\
&= \frac{1}{2} \partial_+ y_\mu \breve{\Theta}_-^{\mu\rho} \bar{E}_\rho{}^\beta(\Delta U) (f^{-1})_{\beta\alpha} - \partial_+ \bar{z}_\alpha\, , \label{eq:bZp_def}
\end{align}
where we used (\ref{eq:bbarE_bFinv})--(\ref{eq:bFinv_bE}). Together with (\ref{eq:byy_coeff}), the auxiliary action (\ref{eq:bS_aux_f}) takes the compact form
\begin{align}\label{eq:bS_aux_compact}
{}^b S_{aux,f} = \frac{\kappa}{2} \int_{\Sigma} d^2\xi &\left[ \frac{1}{2} \breve{\Theta}_-^{\mu\nu} \partial_+ y_\mu \partial_- y_\nu + \bar{u}_+^\beta \left({}^b F^{-1}(\Delta U,\Delta\bar{U})\right)_{\beta\alpha} u_-^\alpha + \bar{Z}_{+\alpha}(\Delta U,\Delta\bar{U}) u_-^\alpha \right. \nonumber\\
&\left. + \bar{u}_+^\beta Z_{-\beta}(\Delta U,\Delta\bar{U}) - \bar{u}_-^\alpha (\alpha^{-1})_{\alpha\beta} u_+^\beta + (\partial_- \bar{z}_\beta) u_+^\beta - \bar{u}_-^\alpha (\partial_+ z_\alpha) \right].
\end{align}

In the fifth step of the generalized Buscher procedure, we vary (\ref{eq:bS_aux_compact}) with respect to $u_\pm^\alpha$ and $\bar{u}_\pm^\alpha$. Because $\Delta U^\alpha$ and $\Delta \bar{U}^\alpha$ depend on the gauge fields according to (\ref{eq:theta_inv})--(\ref{eq:bartheta_inv}), their variation contributes local fermionic beta functions ${}^b\beta^\pm_\alpha$ and ${}^b\bar{\beta}^\pm_\alpha$, defined through
\begin{equation}\label{eq:beta_var_def_path1}
\delta_{\Delta U,\Delta\bar{U}} \left( \frac{{}^b S_{aux,f}}{\kappa} \right) = \int_{\Sigma} d^2\xi \left( \delta u_+^\alpha \, {}^b\beta^+_\alpha + \delta u_-^\alpha \, {}^b\beta^-_\alpha + \delta \bar{u}_+^\alpha \, {}^b\bar{\beta}^+_\alpha + \delta \bar{u}_-^\alpha \, {}^b\bar{\beta}^-_\alpha \right).
\end{equation}
As derived explicitly in Appendix~\ref{app:beta} using the worldsheet antisymmetrization and partial integration prescription of Ref.~\cite{NikolicObricSazdovic2022}, these local fermionic beta functions read
\begin{align}
{}^b\bar{\beta}^\pm_\alpha(V^{(0)},\bar{U}^{(0)}) &= \pm \frac{1}{8} (\Gamma_\mu)_{\alpha\beta} \left( \bar{U}^{(0)\beta} \partial_\mp V^{(0)\mu} - \partial_\mp \bar{U}^{(0)\beta} \, V^{(0)\mu} \right), \label{eq:bbeta_path1}\\
{}^b\beta^\pm_\alpha(V^{(0)},U^{(0)}) &= \pm \frac{1}{8} (\Gamma_\mu)_{\alpha\beta} \left( U^{(0)\beta} \partial_\mp V^{(0)\mu} - \partial_\mp U^{(0)\beta} \, V^{(0)\mu} \right), \label{eq:beta_path1}
\end{align}
where $U^{(0)\alpha} \equiv \Delta U^{(0)\alpha}$ and $\bar{U}^{(0)\alpha} \equiv \Delta \bar{U}^{(0)\alpha}$ denote the zeroth-order solutions for $\Delta U^\alpha$ and $\Delta \bar{U}^\alpha$, while $V^{(0)\mu}$ is the zeroth-order effective bosonic non-local integral
\begin{equation}\label{eq:V0_def}
V^{(0)\mu} = \frac{1}{2} \int_P d\xi^+ \left( \partial_+ y_\nu - \partial_+ \bar{z}_\alpha \Psi^\alpha{}_\nu \right) \Theta_-^{\nu\mu} - \frac{1}{2} \int_P d\xi^- \, \Theta_-^{\mu\nu} \left( \partial_- y_\nu - \bar{\Psi}_\nu{}^\alpha \partial_- z_\alpha \right).
\end{equation}
Taking left Grassmann variations of (\ref{eq:bS_aux_compact}) with respect to $\bar{u}_-^\alpha$, $u_+^\beta$, $\bar{u}_+^\beta$, and $u_-^\alpha$ carefully accounting for Grassmann signs, we obtain the gauge-field equations of motion:
\begin{align}
(\alpha^{-1})_{\alpha\beta} u_+^\beta + \partial_+ z_\alpha - 2 \, {}^b\bar{\beta}^-_\alpha(V^{(0)},\bar{U}^{(0)}) &= 0\, , \label{eq:bf_eom_bum}\\
\bar{u}_-^\alpha (\alpha^{-1})_{\alpha\beta} - \partial_- \bar{z}_\beta + 2 \, {}^b\beta^+_\beta(V^{(0)},U^{(0)}) &= 0\, , \label{eq:bf_eom_up}\\
\left({}^b F^{-1}(\Delta U,\Delta\bar{U})\right)_{\beta\alpha} u_-^\alpha + Z_{-\beta}(\Delta U,\Delta\bar{U}) + 2 \, {}^b\bar{\beta}^+_\beta(V^{(0)},\bar{U}^{(0)}) &= 0\, , \label{eq:bf_eom_bup}\\
\bar{u}_+^\beta \left({}^b F^{-1}(\Delta U,\Delta\bar{U})\right)_{\beta\alpha} + \bar{Z}_{+\alpha}(\Delta U,\Delta\bar{U}) - 2 \, {}^b\beta^-_\alpha(V^{(0)},U^{(0)}) &= 0\, . \label{eq:bf_eom_um}
\end{align}

Following the iterative inversion method \cite{Andriot2013,NikolicObricSazdovic2022}, we split the gauge fields into zeroth-order and first-order parts in the coordinate-dependent perturbations. At zeroth order ($\Delta U, \Delta\bar{U}, {}^b\beta^\pm, {}^b\bar{\beta}^\pm \to 0$), using (\ref{eq:woodbury_pushthrough}), Eqs.~(\ref{eq:bf_eom_bum})--(\ref{eq:bf_eom_um}) yield
\begin{align}
u_+^{(0)\alpha} &= -\alpha^{\alpha\beta} \partial_+ z_\beta\, , \qquad \bar{u}_-^{(0)\alpha} = \partial_- \bar{z}_\beta \alpha^{\beta\alpha} = (\alpha^T)^{\alpha\beta} \partial_- \bar{z}_\beta\, , \label{eq:u0_pm1}\\
u_-^{(0)\alpha} &= -\bar{f}^{\alpha\beta} \partial_- z_\beta + \frac{1}{2} \Psi^\alpha{}_\mu \Theta_-^{\mu\nu} \partial_- y_\nu\, , \qquad \bar{u}_+^{(0)\alpha} = \partial_+ \bar{z}_\beta \bar{f}^{\beta\alpha} - \frac{1}{2} \partial_+ y_\mu \Theta_-^{\mu\nu} \bar{\Psi}_\nu{}^\alpha\, . \label{eq:u0_pm2}
\end{align}
Inserting (\ref{eq:u0_pm1})--(\ref{eq:u0_pm2}) into (\ref{eq:theta_inv})--(\ref{eq:bartheta_inv}) determines the explicit non-local arguments $\Delta U^{(0)\alpha}$ and $\Delta \bar{U}^{(0)\alpha}$:
\begin{align}
\Delta U^{(0)\alpha} &= -\int_P d\xi^+ \, \alpha^{\alpha\beta} \partial_+ z_\beta - \int_P d\xi^- \left( \bar{f}^{\alpha\beta} \partial_- z_\beta - \frac{1}{2} \Psi^\alpha{}_\mu \Theta_-^{\mu\nu} \partial_- y_\nu \right), \label{eq:DeltaU0_path1}\\
\Delta \bar{U}^{(0)\alpha} &= \int_P d\xi^+ \left( \partial_+ \bar{z}_\beta \bar{f}^{\beta\alpha} - \frac{1}{2} \partial_+ y_\mu \Theta_-^{\mu\nu} \bar{\Psi}_\nu{}^\alpha \right) + \int_P d\xi^- \, \partial_- \bar{z}_\beta \alpha^{\beta\alpha}\, . \label{eq:DeltabarU0_path1}
\end{align}
Notice that when $\Delta U^{(0)\alpha}$ and $\Delta \bar{U}^{(0)\alpha}$ enter $\bar{E}_\nu{}^\alpha(\Delta U^{(0)})$ and $E^\alpha{}_\mu(\Delta \bar{U}^{(0)})$, they are contracted with $(\Gamma_\nu)_{\gamma\alpha}$ and $(\Gamma_\mu)_{\gamma\alpha}$, which by the consistency conditions (\ref{eq:consist_components}) annihilate $\Psi^\alpha{}_\rho$ and $\bar{\Psi}_\rho{}^\alpha$ (including the $\frac{1}{2}\Psi\Theta_-\bar{\Psi}$ difference between $\bar{f}^{\alpha\beta}$ and $f^{\alpha\beta}$!), leaving purely $(z,\bar{z})$-dependent expressions:
\begin{align}
(\Gamma_\nu \Delta U^{(0)})_\gamma &= -(\Gamma_\nu)_{\gamma\alpha} \left( \int_P d\xi^+ \, \alpha^{\alpha\beta} \partial_+ z_\beta + \int_P d\xi^- \, f^{\alpha\beta} \partial_- z_\beta \right), \label{eq:Gamma_DeltaU0}\\
(\Gamma_\mu \Delta \bar{U}^{(0)})_\gamma &= (\Gamma_\mu)_{\gamma\alpha} \left( \int_P d\xi^+ \, \partial_+ \bar{z}_\beta f^{\beta\alpha} + \int_P d\xi^- \, \partial_- \bar{z}_\beta \alpha^{\beta\alpha} \right). \label{eq:Gamma_DeltabarU0}
\end{align}

Solving (\ref{eq:bf_eom_bum})--(\ref{eq:bf_eom_um}) up to first order in the coordinate-dependent terms gives the full gauge-field expressions
\begin{align}
u_+^\alpha &= -\alpha^{\alpha\beta} \partial_+ z_\beta + 2 \alpha^{\alpha\beta} \, {}^b\bar{\beta}^-_\beta(V^{(0)},\bar{U}^{(0)})\, , \label{eq:up_full_path1}\\
\bar{u}_-^\alpha &= \partial_- \bar{z}_\beta \alpha^{\beta\alpha} - 2 \, {}^b\beta^+_\beta(V^{(0)},U^{(0)}) \alpha^{\beta\alpha}\, , \label{eq:bum_full_path1}\\
u_-^\alpha &= -{}^b F^{\alpha\beta}(\Delta U^{(0)},\Delta\bar{U}^{(0)}) Z_{-\beta}(\Delta U^{(0)},\Delta\bar{U}^{(0)}) - 2 \bar{f}^{\alpha\beta} \, {}^b\bar{\beta}^+_\beta(V^{(0)},\bar{U}^{(0)})\, , \label{eq:um_full_path1}\\
\bar{u}_+^\beta &= -\bar{Z}_{+\alpha}(\Delta U^{(0)},\Delta\bar{U}^{(0)}) \, {}^b F^{\alpha\beta}(\Delta U^{(0)},\Delta\bar{U}^{(0)}) + 2 \, {}^b\beta^-_\alpha(V^{(0)},U^{(0)}) \bar{f}^{\alpha\beta}\, . \label{eq:bup_full_path1}
\end{align}
Substituting (\ref{eq:up_full_path1})--(\ref{eq:bup_full_path1}) back into the auxiliary action (\ref{eq:bS_aux_compact}) and keeping terms up to linear order in $\Delta U^{(0)},\Delta\bar{U}^{(0)}$, all terms proportional to ${}^b\beta^\pm$ and ${}^b\bar{\beta}^\pm$ cancel by stationarity of the zeroth-order action, yielding
\begin{align}\label{eq:bfS_compact}
{}^{bf} S = \frac{\kappa}{2} \int_{\Sigma} d^2\xi &\left[ \frac{1}{2} \breve{\Theta}_-^{\mu\nu} \partial_+ y_\mu \partial_- y_\nu - \partial_- \bar{z}_\alpha \alpha^{\alpha\beta} \partial_+ z_\beta \right. \nonumber\\
&\left. - \bar{Z}_{+\alpha}(\Delta U^{(0)},\Delta\bar{U}^{(0)}) \, {}^b F^{\alpha\beta}(\Delta U^{(0)},\Delta\bar{U}^{(0)}) Z_{-\beta}(\Delta U^{(0)},\Delta\bar{U}^{(0)}) \right].
\end{align}
Expanding $\bar{Z}_{+\alpha} \, {}^b F^{\alpha\beta} Z_{-\beta}$ via (\ref{eq:Zm_def})--(\ref{eq:bZp_def}) and applying (\ref{eq:byy_coeff}) to restore $\frac{1}{4}\Theta_-^{\mu\nu}$, we arrive at the explicit fully T-dualized action
\begin{align}\label{eq:bfS_expanded}
{}^{bf} S = \kappa \int_{\Sigma} d^2\xi &\left[ \frac{1}{4} \Theta_-^{\mu\nu} \partial_+ y_\mu \partial_- y_\nu - \frac{1}{4} \partial_+ y_\mu \Theta_-^{\mu\nu} \bar{E}_\nu{}^\alpha(\Delta U^{(0)}) \partial_- z_\alpha \right. \nonumber\\
&\left. - \frac{1}{4} \partial_+ \bar{z}_\alpha E^\alpha{}_\mu(\Delta\bar{U}^{(0)}) \Theta_-^{\mu\nu} \partial_- y_\nu + \frac{1}{2} \partial_+ \bar{z}_\alpha \, {}^b F^{\alpha\beta}(\Delta U^{(0)},\Delta\bar{U}^{(0)}) \, \partial_- z_\beta \right. \nonumber\\
&\left. - \frac{1}{2} \partial_- \bar{z}_\alpha \alpha^{\alpha\beta} \partial_+ z_\beta \right],
\end{align}
where
\begin{equation}\label{eq:bF_DeltaU}
{}^b F^{\alpha\beta}(\Delta U^{(0)},\Delta\bar{U}^{(0)}) = \bar{f}^{\alpha\beta} + \frac{1}{2} \Psi^\alpha{}_\mu \Theta_-^{\mu\nu} (\Gamma_\nu \Delta U^{(0)})_\delta f^{\delta\beta} + \frac{1}{2} (\Gamma_\mu \Delta\bar{U}^{(0)})_\gamma f^{\alpha\gamma} \Theta_-^{\mu\nu} \bar{\Psi}_\nu{}^\beta\, .
\end{equation}

Comparing (\ref{eq:bfS_expanded}) with the starting second-order action (\ref{eq:S_starting_gf}) (and its expanded counterpart (\ref{eq:S_expanded_no_gf}) supplemented by $S_{gf}$) under $(x^\mu,\theta^\alpha,\bar{\theta}^\alpha) \to (y_\mu,z_\alpha,\bar{z}_\alpha)$, we read off the complete set of fully T-dualized background fields:
\begin{align}
{}^{bf}\breve{\Pi}_+^{\mu\nu} &= \frac{1}{4} \Theta_-^{\mu\nu}\, , \qquad {}^{bf}\Pi_+^{\mu\nu} = \frac{1}{4} \breve{\Theta}_-^{\mu\nu}\, , \label{eq:bf_fields_Pi}\\
{}^{bf}(F^{-1})^{\alpha\beta}(\Delta U^{(0)},\Delta\bar{U}^{(0)}) &= {}^b F^{\alpha\beta}(\Delta U^{(0)},\Delta\bar{U}^{(0)})\, , \nonumber\\
({}^{bf} F)_{\beta\alpha}(\Delta U^{(0)},\Delta\bar{U}^{(0)}) &= \left({}^b F^{-1}(\Delta U^{(0)},\Delta\bar{U}^{(0)})\right)_{\beta\alpha}\, , \label{eq:bf_fields_F}\\
{}^{bf}(\alpha^{-1})^{\alpha\beta} &= \alpha^{\alpha\beta}\, , \qquad ({}^{bf}\alpha)_{\alpha\beta} = (\alpha^{-1})_{\alpha\beta}\, , \label{eq:bf_fields_alpha}\\
{}^{bf}\bar{E}^\mu{}_\alpha(\Delta U^{(0)}) &= -\frac{1}{2} \Theta_-^{\mu\nu} \bar{E}_\nu{}^\beta(\Delta U^{(0)}) \left({}^b F^{-1}(\Delta U^{(0)},\Delta\bar{U}^{(0)})\right)_{\beta\alpha} \nonumber\\
&= -\frac{1}{2} \breve{\Theta}_-^{\mu\nu} \bar{E}_\nu{}^\beta(\Delta U^{(0)}) (f^{-1})_{\beta\alpha}\, , \label{eq:bf_fields_barE}\\
{}^{bf} E_\alpha{}^\nu(\Delta\bar{U}^{(0)}) &= -\frac{1}{2} \left({}^b F^{-1}(\Delta U^{(0)},\Delta\bar{U}^{(0)})\right)_{\alpha\beta} E^\beta{}_\mu(\Delta\bar{U}^{(0)}) \Theta_-^{\mu\nu} \nonumber\\
&= -\frac{1}{2} (f^{-1})_{\alpha\beta} E^\beta{}_\mu(\Delta\bar{U}^{(0)}) \breve{\Theta}_-^{\mu\nu}\, , \label{eq:bf_fields_E}
\end{align}
where we employed (\ref{eq:bbarE_bFinv})--(\ref{eq:bFinv_bE}) to simplify (\ref{eq:bf_fields_barE})--(\ref{eq:bf_fields_E}). Because $\Delta U^{(0)\alpha}$ and $\Delta\bar{U}^{(0)\alpha}$ are non-local worldsheet line integrals, the fully T-dualized theory ${}^{bf} S$ is non-local and non-geometric.

\section{Path 2: Fermionic followed by bosonic T-dualization (\texorpdfstring{$S \to {}^f S \to {}^{fb} S$}{S -> fS -> fbS}) and commutativity check}
\label{sec:path2}

To determine whether bosonic and fermionic T-dualities commute in the presence of $\theta,\bar{\theta}$-dependent Rarita-Schwinger fields, we now reverse the order of dualizations: starting from the gauge-fixed second-order action (\ref{eq:S_starting_gf}), we first perform generalized Buscher fermionic T-dualization along $\theta^\alpha,\bar{\theta}^\alpha$ to obtain ${}^f S$, and subsequently dualize along the bosonic coordinates $x^\mu$ to obtain ${}^{fb} S$.

\subsection{Fermionic T-dualization of the starting action (\texorpdfstring{$S \to {}^f S$}{S -> fS})}

Applying the five-step generalized Buscher fermionic T-dualization procedure (\ref{eq:Dpm_theta_path1})--(\ref{eq:gf_subst_path1}) directly to the starting gauge-fixed second-order action (\ref{eq:S_starting_gf}), we obtain the gauge-fixed auxiliary action
\begin{align}\label{eq:S_aux_f_path2}
S_{aux,f} = \kappa \int_{\Sigma} d^2\xi &\left[ \Pi_{+\mu\nu} \partial_+ x^\mu \partial_- x^\nu - \frac{1}{2} \bar{u}_-^\alpha (\alpha^{-1})_{\alpha\beta} u_+^\beta \right. \nonumber\\
&\left. + \frac{1}{2} \left( \bar{u}_+^\alpha + \partial_+ x^\mu \bar{E}_\mu{}^\alpha(\Delta U) \right) (f^{-1})_{\alpha\beta} \left( u_-^\beta + E^\beta{}_\nu(\Delta\bar{U}) \partial_- x^\nu \right) \right. \nonumber\\
&\left. + \frac{1}{2} \bar{z}_\alpha (\partial_+ u_-^\alpha - \partial_- u_+^\alpha) + \frac{1}{2} (\partial_+ \bar{u}_-^\alpha - \partial_- \bar{u}_+^\alpha) z_\alpha \right].
\end{align}
By (\ref{eq:barE_finv})--(\ref{eq:breve_Pi_def}), expanding the second term of (\ref{eq:S_aux_f_path2}) isolates the $\Delta U, \Delta\bar{U}$-dependent terms as
\begin{equation}\label{eq:S_DeltaU_path2}
S_{\Delta U,\Delta\bar{U}} = \frac{\kappa}{2} \int_{\Sigma} d^2\xi \left[ \bar{u}_+^\alpha (\Gamma_\nu \Delta\bar{U})_\alpha \partial_- x^\nu + \partial_+ x^\mu (\Gamma_\mu \Delta U)_\beta u_-^\beta \right].
\end{equation}
Varying (\ref{eq:S_aux_f_path2}) with respect to the Lagrange multipliers $\bar{z}_\alpha, z_\alpha$ reproduces (\ref{eq:LM_eom_f}) and restores (\ref{eq:S_starting_gf}). Varying (\ref{eq:S_aux_f_path2}) with respect to the fermionic gauge fields $\bar{u}_-^\alpha$, $u_+^\beta$, $\bar{u}_+^\alpha$, and $u_-^\beta$ produces the equations of motion
\begin{align}
(\alpha^{-1})_{\alpha\beta} u_+^\beta + \partial_+ z_\alpha - 2 \bar{\beta}^-_\alpha(x,\bar{U}^{(0)}) &= 0\, , \label{eq:f_eom_bum}\\
\bar{u}_-^\alpha (\alpha^{-1})_{\alpha\beta} - \partial_- \bar{z}_\beta + 2 \beta^+_\beta(x,U^{(0)}) &= 0\, , \label{eq:f_eom_up}\\
(f^{-1})_{\alpha\beta} \left( u_-^\beta + E^\beta{}_\nu(\Delta\bar{U}) \partial_- x^\nu \right) + \partial_- z_\alpha + 2 \bar{\beta}^+_\alpha(x,\bar{U}^{(0)}) &= 0\, , \label{eq:f_eom_bup}\\
\left( \bar{u}_+^\alpha + \partial_+ x^\mu \bar{E}_\mu{}^\alpha(\Delta U) \right) (f^{-1})_{\alpha\beta} - \partial_+ \bar{z}_\beta - 2 \beta^-_\beta(x,U^{(0)}) &= 0\, , \label{eq:f_eom_um}
\end{align}
where the local fermionic beta functions $\bar{\beta}^\pm_\alpha(x,\bar{U}^{(0)})$ and $\beta^\pm_\alpha(x,U^{(0)})$ arising from the variation of $\Delta\bar{U}^\gamma$ and $\Delta U^\gamma$ in (\ref{eq:S_DeltaU_path2}) are derived in Appendix~\ref{app:beta}:
\begin{align}
\bar{\beta}^\pm_\alpha(x,\bar{U}^{(0)}) &= \pm \frac{1}{8} (\Gamma_\mu)_{\alpha\beta} \left( \bar{U}^{(0)\beta} \partial_\mp x^\mu - \partial_\mp \bar{U}^{(0)\beta} \, x^\mu \right), \label{eq:bbeta_path2}\\
\beta^\pm_\alpha(x,U^{(0)}) &= \pm \frac{1}{8} (\Gamma_\mu)_{\alpha\beta} \left( U^{(0)\beta} \partial_\mp x^\mu - \partial_\mp U^{(0)\beta} \, x^\mu \right). \label{eq:beta_path2}
\end{align}

Solving (\ref{eq:f_eom_bum})--(\ref{eq:f_eom_um}) iteratively up to first order in the coordinate-dependent terms using $f^{\gamma\alpha}(f^{-1})_{\alpha\beta} = \delta^\gamma_\beta$ and $(f^{-1})_{\alpha\beta}f^{\beta\gamma} = \delta_\alpha^\gamma$, we find
\begin{align}
u_+^\alpha &= -\alpha^{\alpha\beta} \partial_+ z_\beta + 2 \alpha^{\alpha\beta} \bar{\beta}^-_\beta(x,\bar{U}^{(0)})\, , \label{eq:up_sol_path2}\\
\bar{u}_-^\alpha &= \partial_- \bar{z}_\beta \alpha^{\beta\alpha} - 2 \beta^+_\beta(x,U^{(0)}) \alpha^{\beta\alpha}\, , \label{eq:bum_sol_path2}\\
u_-^\alpha &= -f^{\alpha\beta} \partial_- z_\beta - E^\alpha{}_\nu(\Delta\bar{U}^{(0)}) \partial_- x^\nu - 2 f^{\alpha\beta} \bar{\beta}^+_\beta(x,\bar{U}^{(0)})\, , \label{eq:um_sol_path2}\\
\bar{u}_+^\alpha &= \partial_+ \bar{z}_\beta f^{\beta\alpha} - \partial_+ x^\mu \bar{E}_\mu{}^\alpha(\Delta U^{(0)}) + 2 \beta^-_\beta(x,U^{(0)}) f^{\beta\alpha}\, , \label{eq:bup_sol_path2}
\end{align}
where the zeroth-order non-local integrals $U^{(0)\alpha} \equiv \Delta U^{(0)\alpha}(x,z)$ and $\bar{U}^{(0)\alpha} \equiv \Delta \bar{U}^{(0)\alpha}(x,\bar{z})$ read
\begin{align}
\Delta U^{(0)\alpha}(x,z) &= -\int_P d\xi^+ \, \alpha^{\alpha\beta} \partial_+ z_\beta - \int_P d\xi^- \left( f^{\alpha\beta} \partial_- z_\beta + \Psi^\alpha{}_\nu \partial_- x^\nu \right), \label{eq:DeltaU0_path2}\\
\Delta \bar{U}^{(0)\alpha}(x,\bar{z}) &= \int_P d\xi^+ \left( \partial_+ \bar{z}_\beta f^{\beta\alpha} - \partial_+ x^\mu \bar{\Psi}_\mu{}^\alpha \right) + \int_P d\xi^- \, \partial_- \bar{z}_\beta \alpha^{\beta\alpha}\, . \label{eq:DeltabarU0_path2}
\end{align}
Substituting (\ref{eq:up_sol_path2})--(\ref{eq:bup_sol_path2}) into (\ref{eq:S_aux_f_path2}), keeping terms up to linear order in $\Delta U^{(0)}, \Delta\bar{U}^{(0)}$, and applying the consistency conditions (\ref{eq:consist_components}) (which eliminate $\bar{\Psi}_\mu{}^\alpha (\Gamma_\nu \Delta\bar{U}^{(0)})_\alpha = 0$ and $(\Gamma_\mu \Delta U^{(0)})_\beta \Psi^\beta{}_\nu = 0$), we obtain the fermionic T-dual action
\begin{align}\label{eq:fS_action}
{}^f S = \kappa \int_{\Sigma} d^2\xi &\left[ \Pi_{+\mu\nu} \partial_+ x^\mu \partial_- x^\nu + \frac{1}{2} \partial_+ \bar{z}_\alpha E^\alpha{}_\nu(\Delta\bar{U}^{(0)}) \partial_- x^\nu - \frac{1}{2} \partial_+ x^\mu \bar{E}_\mu{}^\alpha(\Delta U^{(0)}) \partial_- z_\alpha \right. \nonumber\\
&\left. + \frac{1}{2} \partial_+ \bar{z}_\alpha f^{\alpha\beta} \partial_- z_\beta - \frac{1}{2} \partial_- \bar{z}_\alpha \alpha^{\alpha\beta} \partial_+ z_\beta \right],
\end{align}
where a left superscript ${}^f$ denotes fermionic T-duality. Comparing (\ref{eq:fS_action}) with (\ref{eq:S_expanded_no_gf}) and (\ref{eq:S_starting_gf}), we read off all background fields of the fermionic T-dual theory:
\begin{align}
{}^f\breve{\Pi}_{+\mu\nu} &= \Pi_{+\mu\nu}\, , \qquad {}^f\Pi_{+\mu\nu} = \breve{\Pi}_{+\mu\nu}\, , \label{eq:f_fields_Pi}\\
{}^f(F^{-1})^{\alpha\beta} &= f^{\alpha\beta}\, , \qquad ({}^f F)_{\alpha\beta} = (f^{-1})_{\alpha\beta}\, , \qquad {}^f(\alpha^{-1})^{\alpha\beta} = \alpha^{\alpha\beta}\, , \label{eq:f_fields_F}\\
{}^f\bar{E}_{\mu\beta}(\Delta U^{(0)}) &= -\bar{E}_\mu{}^\alpha(\Delta U^{(0)}) (f^{-1})_{\alpha\beta}\, , \qquad {}^f E_{\beta\nu}(\Delta\bar{U}^{(0)}) = (f^{-1})_{\beta\alpha} E^\alpha{}_\nu(\Delta\bar{U}^{(0)})\, . \label{eq:f_fields_E}
\end{align}
In sharp contrast to the $x^\mu$-dependent RR model of Ref.~\cite{NikolicObric2022Combined}---where ${}^f S$ was purely local while ${}^b S$ was non-local---here the fermionic T-dual theory ${}^f S$ is \emph{already non-local} because the initial Rarita-Schwinger fields depend on $\theta^\alpha$ and $\bar{\theta}^\alpha$.

\subsection{Bosonic T-dualization of \texorpdfstring{${}^f S$}{fS} (\texorpdfstring{${}^f S \to {}^{fb} S$}{fS -> fbS})}

Next, we dualize the fermionic T-dual action (\ref{eq:fS_action}) along all bosonic coordinates $x^\mu$. Crucially, let us inspect how $x^\mu$ enters ${}^f S$: inside $\bar{E}_\mu{}^\alpha(\Delta U^{(0)}) = \bar{\Psi}_\mu{}^\alpha + (\Gamma_\mu\Delta U^{(0)})_\gamma f^{\gamma\alpha}$ and $E^\alpha{}_\nu(\Delta\bar{U}^{(0)}) = \Psi^\alpha{}_\nu + (\Gamma_\nu\Delta\bar{U}^{(0)})_\gamma f^{\alpha\gamma}$, the non-local integrals (\ref{eq:DeltaU0_path2})--(\ref{eq:DeltabarU0_path2}) are contracted with $(\Gamma_\mu)_{\gamma\delta}$ and $(\Gamma_\nu)_{\gamma\delta}$. By virtue of the consistency conditions $(\Gamma_\mu)_{\gamma\delta}\Psi^\delta{}_\rho = 0$ and $(\Gamma_\nu)_{\gamma\delta}\bar{\Psi}_\rho{}^\delta = 0$ in (\ref{eq:consist_components}), the $\partial_\pm x^\rho$-dependent terms inside (\ref{eq:DeltaU0_path2})--(\ref{eq:DeltabarU0_path2}) drop out identically when contracted with $\Gamma_\mu$, reproducing (\ref{eq:Gamma_DeltaU0})--(\ref{eq:Gamma_DeltabarU0})! Consequently, $\bar{E}_\mu{}^\alpha(\Delta U^{(0)})$ and $E^\alpha{}_\nu(\Delta\bar{U}^{(0)})$ in (\ref{eq:fS_action}) are completely independent of $x^\mu$, so ${}^f S$ possesses an exact global shift isometry $x^\mu \to x^\mu + a^\mu$ and generates \emph{no} bosonic $\beta_\mu^\pm$ functions.

Localizing $x^\mu \to x^\mu + a^\mu(\xi)$ via $\partial_\pm x^\mu \to D_\pm x^\mu = \partial_\pm x^\mu + v_\pm^\mu$, adding the Lagrange multiplier term $\frac{\kappa}{2}\int_\Sigma d^2\xi \, (v_+^\mu \partial_- y_\mu - v_-^\mu \partial_+ y_\mu)$, and fixing the gauge $x^\mu = \text{const}$ ($D_\pm x^\mu \to v_\pm^\mu$), we obtain the auxiliary action
\begin{align}\label{eq:fS_aux_b}
{}^f S_{aux,b} = \kappa \int_{\Sigma} d^2\xi &\left[ v_+^\mu \Pi_{+\mu\nu} v_-^\nu + \frac{1}{2} \partial_+ \bar{z}_\alpha E^\alpha{}_\nu(\Delta\bar{U}^{(0)}) v_-^\nu - \frac{1}{2} v_+^\mu \bar{E}_\mu{}^\alpha(\Delta U^{(0)}) \partial_- z_\alpha \right. \nonumber\\
&\left. + \frac{1}{2} \partial_+ \bar{z}_\alpha f^{\alpha\beta} \partial_- z_\beta - \frac{1}{2} \partial_- \bar{z}_\alpha \alpha^{\alpha\beta} \partial_+ z_\beta + \frac{1}{2} (v_+^\mu \partial_- y_\mu - v_-^\mu \partial_+ y_\mu) \right].
\end{align}
Introducing the shifted bosonic dual currents
\begin{equation}\label{eq:Ypm_def_path2}
Y_{+\mu}(\Delta\bar{U}^{(0)}) \equiv \partial_+ y_\mu - \partial_+ \bar{z}_\alpha E^\alpha{}_\mu(\Delta\bar{U}^{(0)})\, , \qquad Y_{-\mu}(\Delta U^{(0)}) \equiv \partial_- y_\mu - \bar{E}_\mu{}^\alpha(\Delta U^{(0)}) \partial_- z_\alpha\, ,
\end{equation}
the action (\ref{eq:fS_aux_b}) simplifies to
\begin{align}\label{eq:fS_aux_b_compact}
{}^f S_{aux,b} = \kappa \int_{\Sigma} d^2\xi &\left[ v_+^\mu \Pi_{+\mu\nu} v_-^\nu + \frac{1}{2} v_+^\mu Y_{-\mu}(\Delta U^{(0)}) - \frac{1}{2} Y_{+\nu}(\Delta\bar{U}^{(0)}) v_-^\nu \right. \nonumber\\
&\left. + \frac{1}{2} \partial_+ \bar{z}_\alpha f^{\alpha\beta} \partial_- z_\beta - \frac{1}{2} \partial_- \bar{z}_\alpha \alpha^{\alpha\beta} \partial_+ z_\beta \right].
\end{align}
Varying (\ref{eq:fS_aux_b_compact}) with respect to $v_+^\mu$ and $v_-^\nu$ gives
\begin{equation}\label{eq:fb_eom_v}
\Pi_{+\mu\nu} v_-^\nu = -\frac{1}{2} Y_{-\mu}(\Delta U^{(0)})\, , \qquad v_+^\mu \Pi_{+\mu\nu} = \frac{1}{2} Y_{+\nu}(\Delta\bar{U}^{(0)})\, ,
\end{equation}
whose solutions are
\begin{equation}\label{eq:fb_sol_v}
v_-^\mu = -\frac{1}{2} \Theta_-^{\mu\nu} Y_{-\nu}(\Delta U^{(0)})\, , \qquad v_+^\mu = \frac{1}{2} Y_{+\nu}(\Delta\bar{U}^{(0)}) \Theta_-^{\nu\mu}\, .
\end{equation}
Note also that substituting the zeroth-order parts of (\ref{eq:fb_sol_v}), $v_-^{(0)\nu} = -\frac{1}{2}\Theta_-^{\nu\rho}(\partial_- y_\rho - \bar{\Psi}_\rho{}^\beta\partial_- z_\beta)$ and $v_+^{(0)\mu} = \frac{1}{2}(\partial_+ y_\rho - \partial_+\bar{z}_\beta\Psi^\beta{}_\rho)\Theta_-^{\rho\mu}$, for $\partial_\pm x^\mu$ inside (\ref{eq:DeltaU0_path2})--(\ref{eq:DeltabarU0_path2}) converts $f^{\alpha\beta}$ into $\bar{f}^{\alpha\beta} = f^{\alpha\beta} + \frac{1}{2}\Psi^\alpha{}_\mu\Theta_-^{\mu\nu}\bar{\Psi}_\nu{}^\beta$, reproducing the exact Path~1 integrals (\ref{eq:DeltaU0_path1})--(\ref{eq:DeltabarU0_path1})!

Inserting (\ref{eq:fb_sol_v}) back into (\ref{eq:fS_aux_b_compact}) and retaining terms up to linear order in $\Delta U^{(0)}, \Delta\bar{U}^{(0)}$, we obtain the fully T-dualized action along Path~2:
\begin{align}\label{eq:fbS_final}
{}^{fb} S &= \kappa \int_{\Sigma} d^2\xi \left[ \frac{1}{4} Y_{+\mu}(\Delta\bar{U}^{(0)}) \Theta_-^{\mu\nu} Y_{-\nu}(\Delta U^{(0)}) + \frac{1}{2} \partial_+ \bar{z}_\alpha f^{\alpha\beta} \partial_- z_\beta - \frac{1}{2} \partial_- \bar{z}_\alpha \alpha^{\alpha\beta} \partial_+ z_\beta \right] \nonumber\\
&= \kappa \int_{\Sigma} d^2\xi \left[ \frac{1}{4} \Theta_-^{\mu\nu} \partial_+ y_\mu \partial_- y_\nu - \frac{1}{4} \partial_+ y_\mu \Theta_-^{\mu\nu} \bar{E}_\nu{}^\alpha(\Delta U^{(0)}) \partial_- z_\alpha \right. \nonumber\\
&\qquad\qquad\quad \left. - \frac{1}{4} \partial_+ \bar{z}_\alpha E^\alpha{}_\mu(\Delta\bar{U}^{(0)}) \Theta_-^{\mu\nu} \partial_- y_\nu + \frac{1}{2} \partial_+ \bar{z}_\alpha \, {}^b F^{\alpha\beta}(\Delta U^{(0)},\Delta\bar{U}^{(0)}) \, \partial_- z_\beta \right. \nonumber\\
&\qquad\qquad\quad \left. - \frac{1}{2} \partial_- \bar{z}_\alpha \alpha^{\alpha\beta} \partial_+ z_\beta \right],
\end{align}
from which all background fields ${}^{fb}\breve{\Pi}_+^{\mu\nu}$, ${}^{fb}\Pi_+^{\mu\nu}$, ${}^{fb}(F^{-1})^{\alpha\beta}$, ${}^{fb}(\alpha^{-1})^{\alpha\beta}$, ${}^{fb}\bar{E}^\mu{}_\alpha$, and ${}^{fb} E_\alpha{}^\nu$ are read off and take the exact expressions (\ref{eq:bf_fields_Pi})--(\ref{eq:bf_fields_E}).

\subsection{Commutativity of bosonic and fermionic T-dualities}

Comparing (\ref{eq:bfS_expanded}) and (\ref{eq:fbS_final}), together with (\ref{eq:DeltaU0_path1})--(\ref{eq:Gamma_DeltabarU0}) and (\ref{eq:DeltaU0_path2})--(\ref{eq:DeltabarU0_path2}), we establish that
\begin{equation}\label{eq:commutativity_S}
{}^{bf} S = {}^{fb} S\, ,
\end{equation}
and that every T-dual background field (\ref{eq:bf_fields_Pi})--(\ref{eq:bf_fields_E}) as well as the non-local arguments $\Delta U^{(0)\alpha}$ and $\Delta\bar{U}^{(0)\alpha}$ agree identically between the two dualization paths.

Moreover, let us verify that the T-dual transformation laws connecting $(y_\mu,z_\alpha,\bar{z}_\alpha)$ to the initial supercoordinates $(x^\mu,\theta^\alpha,\bar{\theta}^\alpha)$ also coincide along both paths. Along Path~2, combining $u_\pm^\alpha = \partial_\pm \theta^\alpha$, $\bar{u}_\pm^\alpha = \partial_\pm \bar{\theta}^\alpha$, $\Delta U = \theta$, $\Delta\bar{U} = \bar{\theta}$ with (\ref{eq:f_eom_bum})--(\ref{eq:f_eom_um}) gives directly
\begin{align}
\partial_+ z_\alpha &\cong -(\alpha^{-1})_{\alpha\beta} \partial_+ \theta^\beta + 2 \bar{\beta}^-_\alpha(x,\bar{\theta})\, , \label{eq:trans_dzp}\\
\partial_- z_\alpha &\cong -(f^{-1})_{\alpha\beta} \left( \partial_- \theta^\beta + E^\beta{}_\nu(\bar{\theta}) \partial_- x^\nu \right) - 2 \bar{\beta}^+_\alpha(x,\bar{\theta})\, , \label{eq:trans_dzm}\\
\partial_+ \bar{z}_\alpha &\cong \left( \partial_+ \bar{\theta}^\beta + \partial_+ x^\mu \bar{E}_\mu{}^\beta(\theta) \right) (f^{-1})_{\beta\alpha} - 2 \beta^-_\alpha(x,\theta)\, , \label{eq:trans_dbzp}\\
\partial_- \bar{z}_\alpha &\cong \partial_- \bar{\theta}^\beta (\alpha^{-1})_{\beta\alpha} + 2 \beta^+_\alpha(x,\theta)\, , \label{eq:trans_dbzm}
\end{align}
and inserting (\ref{eq:trans_dzm})--(\ref{eq:trans_dbzp}) into (\ref{eq:fb_eom_v}) with $v_\pm^\mu = \partial_\pm x^\mu$ (noting that $\bar{E}_\mu{}^\alpha(\theta)\bar{\beta}^+_\alpha(x,\bar{\theta}) = 0$ and $\beta^-_\alpha(x,\theta)E^\alpha{}_\mu(\bar{\theta}) = 0$ identically by the consistency conditions (\ref{eq:consist_components})!) yields
\begin{align}
\partial_- y_\mu &\cong -2 \breve{\Pi}_{+\mu\nu} \partial_- x^\nu - \bar{E}_\mu{}^\alpha(\theta) (f^{-1})_{\alpha\beta} \partial_- \theta^\beta\, , \label{eq:trans_dym}\\
\partial_+ y_\mu &\cong 2 \partial_+ x^\nu \breve{\Pi}_{+\nu\mu} + \partial_+ \bar{\theta}^\alpha (f^{-1})_{\alpha\beta} E^\beta{}_\mu(\bar{\theta})\, . \label{eq:trans_dyp}
\end{align}
Conversely, along Path~1, substituting (\ref{eq:barpi_sol})--(\ref{eq:pi_sol}) into (\ref{eq:tdual-})--(\ref{eq:tdual+}) immediately reproduces (\ref{eq:trans_dym})--(\ref{eq:trans_dyp}) and maps $V^{(0)\mu} \cong x^\mu$ (with $x^\mu(\xi_0)=0$), $U^{(0)\alpha} \cong \theta^\alpha$, $\bar{U}^{(0)\alpha} \cong \bar{\theta}^\alpha$, so ${}^b\bar{\beta}^\pm_\alpha(V^{(0)},\bar{U}^{(0)}) \cong \bar{\beta}^\pm_\alpha(x,\bar{\theta})$ and ${}^b\beta^\pm_\alpha(V^{(0)},U^{(0)}) \cong \beta^\pm_\alpha(x,\theta)$. Inserting (\ref{eq:trans_dym})--(\ref{eq:trans_dyp}) into (\ref{eq:bf_eom_bum})--(\ref{eq:bf_eom_um}) via (\ref{eq:bbarE_bFinv})--(\ref{eq:bFinv_bE}) then reproduces (\ref{eq:trans_dzp})--(\ref{eq:trans_dbzm}) identically. Hence bosonic and fermionic T-dualities commute completely, while the two intermediate theories distinguish how non-locality enters: along Path~1 the intermediate theory ${}^b S$ is local and becomes non-local only after fermionic T-duality, whereas along Path~2 the intermediate theory ${}^f S$ becomes non-local immediately at the first step.

\section{Non-(anti)commutativity and nonassociativity of T-dual superspace}
\label{sec:brackets}

Having established the T-dual actions and transformation laws, we now determine how combined bosonic and fermionic T-duality deforms the canonical graded Poisson bracket structure and associativity of target superspace.

\subsection{Canonical momenta and canonical form of T-dual transformation laws}

The starting gauge-fixed theory (\ref{eq:S_starting_gf}) (equivalently (\ref{eq:S_expanded_no_gf}) plus (\ref{eq:Sgf_final})) is a local geometric theory defined on the phase space spanned by the supercoordinates $(x^\mu,\theta^\alpha,\bar{\theta}^\alpha)$ and their canonically conjugate momenta $(\pi_\mu,\pi_\alpha,\bar{\pi}_\alpha)$. Varying (\ref{eq:S_starting_gf}) with respect to $\dot{x}^\mu$, $\dot{\theta}^\alpha$, and $\dot{\bar{\theta}}^\alpha$ (using left Grassmann derivatives for the fermionic velocities, matching the kinetic convention $-\pi_\alpha\dot{\theta}^\alpha + \dot{\bar{\theta}}^\alpha\bar{\pi}_\alpha = \dot{\theta}^\alpha\pi_\alpha + \dot{\bar{\theta}}^\alpha\bar{\pi}_\alpha$ in (\ref{eq:S0_action})), we obtain the canonical momenta of the gauge-fixed starting theory:
\begin{align}
\pi_\mu &= \frac{\delta S}{\delta \dot{x}^\mu} = \kappa \left[ \breve{\Pi}_{+\mu\nu} \partial_- x^\nu + \partial_+ x^\nu \breve{\Pi}_{+\nu\mu} \right. \nonumber\\
&\qquad\qquad\quad\left. + \frac{1}{2} \partial_+ \bar{\theta}^\alpha (f^{-1})_{\alpha\beta} E^\beta{}_\mu(\bar{\theta}) + \frac{1}{2} \bar{E}_\mu{}^\alpha(\theta) (f^{-1})_{\alpha\beta} \partial_- \theta^\beta \right], \label{eq:can_pimu}\\
\pi_\alpha &= \frac{\delta_L S}{\delta \dot{\theta}^\alpha} = -\frac{\kappa}{2} \left[ \left( \partial_+ \bar{\theta}^\beta + \partial_+ x^\mu \bar{E}_\mu{}^\beta(\theta) \right) (f^{-1})_{\beta\alpha} - \partial_- \bar{\theta}^\beta (\alpha^{-1})_{\beta\alpha} \right], \label{eq:can_pialpha}\\
\bar{\pi}_\alpha &= \frac{\delta_L S}{\delta \dot{\bar{\theta}}^\alpha} = \frac{\kappa}{2} \left[ (f^{-1})_{\alpha\beta} \left( \partial_- \theta^\beta + E^\beta{}_\nu(\bar{\theta}) \partial_- x^\nu \right) - (\alpha^{-1})_{\alpha\beta} \partial_+ \theta^\beta \right]. \label{eq:can_barpialpha}
\end{align}
At equal worldsheet time $\tau$, the canonical variables satisfy the standard graded Poisson brackets
\begin{equation}\label{eq:canonical_GPB}
\{x^\mu(\sigma), \pi_\nu(\bar{\sigma})\} = \delta^\mu_\nu \delta(\sigma - \bar{\sigma})\, , \qquad \{\theta^\alpha(\sigma), \pi_\beta(\bar{\sigma})\}_+ = \{\bar{\theta}^\alpha(\sigma), \bar{\pi}_\beta(\bar{\sigma})\}_+ = \delta^\alpha_\beta \delta(\sigma - \bar{\sigma})\, ,
\end{equation}
with all remaining fundamental brackets vanishing. Here the equal-$\tau$ graded Poisson bracket of two homogeneous phase-space functionals $F$ and $G$ of Grassmann parities $|F|,|G| \in \{0,1\}$ is defined by
\begin{align}\label{eq:GPB_def}
\{F,G\} = \int d\sigma' &\left[ \left( \frac{\delta_R F}{\delta x^\mu(\sigma')} \frac{\delta_L G}{\delta \pi_\mu(\sigma')} - \frac{\delta_R F}{\delta \pi_\mu(\sigma')} \frac{\delta_L G}{\delta x^\mu(\sigma')} \right) + \frac{\delta_R F}{\delta \theta^\alpha(\sigma')} \frac{\delta_L G}{\delta \pi_\alpha(\sigma')} \right. \nonumber\\
&\left. + \frac{\delta_R F}{\delta \pi_\alpha(\sigma')} \frac{\delta_L G}{\delta \theta^\alpha(\sigma')} + \frac{\delta_R F}{\delta \bar{\theta}^\alpha(\sigma')} \frac{\delta_L G}{\delta \bar{\pi}_\alpha(\sigma')} + \frac{\delta_R F}{\delta \bar{\pi}_\alpha(\sigma')} \frac{\delta_L G}{\delta \bar{\theta}^\alpha(\sigma')} \right],
\end{align}
which obeys graded skew-symmetry $\{F,G\} = -(-1)^{|F||G|}\{G,F\}$ (we write $\{F,G\}_+$ when $|F|=|G|=1$ to emphasize symmetry) and the super-Leibniz rule $\{F_1 F_2, G\} = F_1\{F_2,G\} + (-1)^{|F_2||G|}\{F_1,G\}F_2$.

To compute equal-$\tau$ brackets of the T-dual supercoordinates $(y_\mu,z_\alpha,\bar{z}_\alpha)$, we express their $\sigma$-derivatives $\partial_\sigma = \frac{1}{2}(\partial_+ - \partial_-)$ in canonical form using (\ref{eq:trans_dzp})--(\ref{eq:trans_dyp}) and (\ref{eq:can_pimu})--(\ref{eq:can_barpialpha}):
\begin{align}
\partial_\sigma y_\mu &\cong \frac{1}{\kappa} \pi_\mu\, , \label{eq:dsigma_y}\\
\partial_\sigma z_\alpha &\cong \frac{1}{\kappa} \bar{\pi}_\alpha + \bar{\beta}^0_\alpha(x,\bar{\theta})\, , \label{eq:dsigma_z}\\
\partial_\sigma \bar{z}_\alpha &\cong -\frac{1}{\kappa} \pi_\alpha - \beta^0_\alpha(x,\theta)\, , \label{eq:dsigma_barz}
\end{align}
where $\bar{\beta}^0_\alpha \equiv \bar{\beta}^+_\alpha + \bar{\beta}^-_\alpha$ and $\beta^0_\alpha \equiv \beta^+_\alpha + \beta^-_\alpha$ follow from (\ref{eq:bbeta_path2})--(\ref{eq:beta_path2}) via $\partial_- - \partial_+ = -2\partial_\sigma$:
\begin{align}
\bar{\beta}^0_\alpha(x,\bar{\theta}) &= \frac{1}{4} (\Gamma_\mu)_{\alpha\beta} \left( \partial_\sigma \bar{\theta}^\beta \, x^\mu - \bar{\theta}^\beta \, \partial_\sigma x^\mu \right), \label{eq:bbeta0}\\
\beta^0_\alpha(x,\theta) &= \frac{1}{4} (\Gamma_\mu)_{\alpha\beta} \left( \partial_\sigma \theta^\beta \, x^\mu - \theta^\beta \, \partial_\sigma x^\mu \right). \label{eq:beta0}
\end{align}
Thus (\ref{eq:dsigma_z}) and (\ref{eq:dsigma_barz}) take the explicit canonical forms
\begin{align}
\partial_\sigma z_\alpha(\sigma) &\cong \frac{1}{\kappa} \bar{\pi}_\alpha(\sigma) + \frac{1}{4} (\Gamma_\mu)_{\alpha\beta} \left( \partial_\sigma \bar{\theta}^\beta(\sigma) \, x^\mu(\sigma) - \bar{\theta}^\beta(\sigma) \, \partial_\sigma x^\mu(\sigma) \right), \label{eq:dsigma_z_explicit}\\
\partial_\sigma \bar{z}_\alpha(\sigma) &\cong -\frac{1}{\kappa} \pi_\alpha(\sigma) - \frac{1}{4} (\Gamma_\mu)_{\alpha\beta} \left( \partial_\sigma \theta^\beta(\sigma) \, x^\mu(\sigma) - \theta^\beta(\sigma) \, \partial_\sigma x^\mu(\sigma) \right). \label{eq:dsigma_barz_explicit}
\end{align}

\subsection{Equal-\texorpdfstring{$\tau$}{tau} graded Poisson brackets and winding numbers}

Evaluating the graded Poisson brackets (\ref{eq:GPB_def}) among the $\sigma$-derivatives (\ref{eq:dsigma_y}), (\ref{eq:dsigma_z_explicit}), and (\ref{eq:dsigma_barz_explicit}) (noting that $\bar{\beta}^0_\alpha$ and $\beta^0_\alpha$ depend purely on coordinates and their $\sigma$-derivatives, so $\{\bar{\beta}^0,\bar{\beta}^0\}_+ = \{\beta^0,\beta^0\}_+ = \{\bar{\beta}^0,\beta^0\}_+ = 0$ identically), we find for all six pairs:
\begin{align}
\{\partial_{\sigma_1} y_\mu(\sigma_1), \partial_{\sigma_2} y_\nu(\sigma_2)\} &\cong 0\, , \label{eq:dPB_yy}\\
\{\partial_{\sigma_1} y_\mu(\sigma_1), \partial_{\sigma_2} z_\alpha(\sigma_2)\} &\cong \frac{1}{4\kappa} (\Gamma_\mu)_{\alpha\beta} \left[ -\partial_{\sigma_2} \bar{\theta}^\beta(\sigma_2) \delta(\sigma_1 - \sigma_2) + \bar{\theta}^\beta(\sigma_2) \partial_{\sigma_2} \delta(\sigma_1 - \sigma_2) \right], \label{eq:dPB_yz}\\
\{\partial_{\sigma_1} y_\mu(\sigma_1), \partial_{\sigma_2} \bar{z}_\alpha(\sigma_2)\} &\cong -\frac{1}{4\kappa} (\Gamma_\mu)_{\alpha\beta} \left[ -\partial_{\sigma_2} \theta^\beta(\sigma_2) \delta(\sigma_1 - \sigma_2) + \theta^\beta(\sigma_2) \partial_{\sigma_2} \delta(\sigma_1 - \sigma_2) \right], \label{eq:dPB_ybarz}\\
\{\partial_{\sigma_1} z_\alpha(\sigma_1), \partial_{\sigma_2} z_\beta(\sigma_2)\}_+ &\cong \frac{1}{4\kappa} (\Gamma_\mu)_{\alpha\beta} \Big[ x^\mu(\sigma_2) \partial_{\sigma_2} \delta(\sigma_1 - \sigma_2) - \partial_{\sigma_2} x^\mu(\sigma_2) \delta(\sigma_1 - \sigma_2) \nonumber\\
&\qquad\qquad\quad + x^\mu(\sigma_1) \partial_{\sigma_1} \delta(\sigma_1 - \sigma_2) - \partial_{\sigma_1} x^\mu(\sigma_1) \delta(\sigma_1 - \sigma_2) \Big], \label{eq:dPB_zz}\\
\{\partial_{\sigma_1} \bar{z}_\alpha(\sigma_1), \partial_{\sigma_2} \bar{z}_\beta(\sigma_2)\}_+ &\cong \frac{1}{4\kappa} (\Gamma_\mu)_{\alpha\beta} \Big[ x^\mu(\sigma_2) \partial_{\sigma_2} \delta(\sigma_1 - \sigma_2) - \partial_{\sigma_2} x^\mu(\sigma_2) \delta(\sigma_1 - \sigma_2) \nonumber\\
&\qquad\qquad\quad + x^\mu(\sigma_1) \partial_{\sigma_1} \delta(\sigma_1 - \sigma_2) - \partial_{\sigma_1} x^\mu(\sigma_1) \delta(\sigma_1 - \sigma_2) \Big], \label{eq:dPB_barzbarz}\\
\{\partial_{\sigma_1} z_\alpha(\sigma_1), \partial_{\sigma_2} \bar{z}_\beta(\sigma_2)\}_+ &\cong 0\, , \label{eq:dPB_zbarz}
\end{align}
where in (\ref{eq:dPB_zz}) and (\ref{eq:dPB_barzbarz}) we used the symmetry $(\Gamma_\mu)_{\alpha\beta} = (\Gamma_\mu)_{\beta\alpha}$ (and in (\ref{eq:dPB_barzbarz}) the two minus signs from $-\frac{1}{\kappa}\pi_\alpha$ and $-\beta^0_\beta$ cancel to produce a positive sign).

Integrating Eqs.~(\ref{eq:dPB_yy})--(\ref{eq:dPB_zbarz}) twice with respect to $\sigma_1$ and $\sigma_2$ as detailed in Appendix~\ref{app:brackets}, we obtain the equal-$\tau$ graded Poisson bracket algebra of the T-dual supercoordinates:
\begin{align}
\{y_\mu(\sigma), y_\nu(\bar{\sigma})\} &\cong 0\, , \label{eq:PB_yy}\\
\{y_\mu(\sigma), z_\alpha(\bar{\sigma})\} &\cong \frac{1}{4\kappa} (\Gamma_\mu)_{\alpha\beta} \left[ 2 \bar{\theta}^\beta(\sigma) - \bar{\theta}^\beta(\bar{\sigma}) \right] H(\sigma - \bar{\sigma})\, , \label{eq:PB_yz}\\
\{y_\mu(\sigma), \bar{z}_\alpha(\bar{\sigma})\} &\cong -\frac{1}{4\kappa} (\Gamma_\mu)_{\alpha\beta} \left[ 2 \theta^\beta(\sigma) - \theta^\beta(\bar{\sigma}) \right] H(\sigma - \bar{\sigma})\, , \label{eq:PB_ybarz}\\
\{z_\alpha(\sigma), z_\beta(\bar{\sigma})\}_+ &\cong \frac{3}{4\kappa} (\Gamma_\mu)_{\alpha\beta} \left[ x^\mu(\sigma) - x^\mu(\bar{\sigma}) \right] H(\sigma - \bar{\sigma})\, , \label{eq:PB_zz}\\
\{\bar{z}_\alpha(\sigma), \bar{z}_\beta(\bar{\sigma})\}_+ &\cong \frac{3}{4\kappa} (\Gamma_\mu)_{\alpha\beta} \left[ x^\mu(\sigma) - x^\mu(\bar{\sigma}) \right] H(\sigma - \bar{\sigma})\, , \label{eq:PB_barzbarz}\\
\{z_\alpha(\sigma), \bar{z}_\beta(\bar{\sigma})\}_+ &\cong 0\, , \label{eq:PB_zbarz}
\end{align}
where $H(x) = -H(-x)$ is the periodic worldsheet step function defined in (\ref{eq:H_step_def}).

Let us examine the physical content of Eqs.~(\ref{eq:PB_yy})--(\ref{eq:PB_zbarz}). At coincident worldsheet points $\sigma = \bar{\sigma}$, all brackets vanish because $H(0) = 0$. For separated points $\sigma \neq \bar{\sigma}$, we obtain both mixed bosonic-fermionic noncommutativity (\ref{eq:PB_yz})--(\ref{eq:PB_ybarz}) linearly proportional to the initial fermionic coordinates $\bar{\theta}^\beta,\theta^\beta$, and genuine fermionic non-anticommutativity (\ref{eq:PB_zz})--(\ref{eq:PB_barzbarz}) linearly proportional to the initial bosonic coordinate difference $x^\mu(\sigma) - x^\mu(\bar{\sigma})$ contracted with the symmetric gamma matrix $(\Gamma_\mu)_{\alpha\beta}$! In particular, when the closed superstring winds around compactified target-space circles, setting $\sigma - \bar{\sigma} = 2\pi$ (so that $H(2\pi) = 1$) and imposing the closed-string boundary conditions
\begin{equation}\label{eq:winding_bc}
x^\mu(\sigma + 2\pi) - x^\mu(\sigma) = 2\pi N^\mu\, , \qquad \theta^\alpha(\sigma + 2\pi) = \theta^\alpha(\sigma)\, , \qquad \bar{\theta}^\alpha(\sigma + 2\pi) = \bar{\theta}^\alpha(\sigma)\, ,
\end{equation}
where $N^\mu \in \mathbb{Z}$ are the bosonic winding numbers, the nontrivial T-dual graded brackets at $\sigma - \bar{\sigma} = 2\pi$ reduce to
\begin{align}
\{y_\mu(\sigma + 2\pi), z_\alpha(\sigma)\} &\cong \frac{1}{4\kappa} (\Gamma_\mu)_{\alpha\beta} \bar{\theta}^\beta(\sigma)\, , \label{eq:PB_wind_yz}\\
\{y_\mu(\sigma + 2\pi), \bar{z}_\alpha(\sigma)\} &\cong -\frac{1}{4\kappa} (\Gamma_\mu)_{\alpha\beta} \theta^\beta(\sigma)\, , \label{eq:PB_wind_ybarz}\\
\{z_\alpha(\sigma + 2\pi), z_\beta(\sigma)\}_+ &\cong \frac{3\pi}{2\kappa} (\Gamma_\mu)_{\alpha\beta} N^\mu\, , \label{eq:PB_wind_zz}\\
\{\bar{z}_\alpha(\sigma + 2\pi), \bar{z}_\beta(\sigma)\}_+ &\cong \frac{3\pi}{2\kappa} (\Gamma_\mu)_{\alpha\beta} N^\mu\, . \label{eq:PB_wind_barzbarz}
\end{align}
Equations (\ref{eq:PB_zz})--(\ref{eq:PB_barzbarz}) and (\ref{eq:PB_wind_zz})--(\ref{eq:PB_wind_barzbarz}) provide a direct closed-string T-dual realization of the mechanism envisaged by Schwarz and van Nieuwenhuizen \cite{SchwarzVanNieuwenhuizen} and formulated in covariant superstring theory by de Boer, Grassi, and van Nieuwenhuizen \cite{deBoerGrassiVanNieuwenhuizen} and Grassi and Tamassia \cite{GrassiTamassia} (see also Refs.~\cite{OoguriVafa2003,Seiberg2003}): the anticommutator (graded Poisson bracket) of two fermionic T-dual coordinates yields a symmetric $(\Gamma_\mu)_{\alpha\beta}$ Clifford/supersymmetry-like structure linear in the bosonic coordinates $x^\mu$, and upon closing the string around a compact dimension ($\sigma \to \sigma + 2\pi$), generates the topological bosonic winding charges $N^\mu$ (which correspond via T-duality to quantized target-space Kaluza-Klein momenta in the dual frame).

\subsection{Nonassociativity of T-dual superspace}

Finally, we investigate whether the T-dual supercoordinates $(y_\mu,z_\alpha,\bar{z}_\alpha)$ obey the graded Jacobi identity. For any three homogeneous observables $A,B,C$ of Grassmann parities $|A|,|B|,|C| \in \{0,1\}$, the cyclic graded Jacobiator is defined as
\begin{equation}\label{eq:Jacobiator_def}
\mathcal{J}(A,B,C) \equiv (-1)^{|A||C|} \{A, \{B, C\}\} + (-1)^{|B||A|} \{B, \{C, A\}\} + (-1)^{|C||B|} \{C, \{A, B\}\}\, .
\end{equation}
Following the single-integration procedure of Ref.~\cite{NikolicObricSazdovic2022} (see Appendix~\ref{app:brackets}), we compute the nested graded brackets by differentiating with respect to the outer worldsheet coordinate via (\ref{eq:dsigma_y}), (\ref{eq:dsigma_z_explicit}), (\ref{eq:dsigma_barz_explicit}), applying (\ref{eq:canonical_GPB}), and integrating once.

For the mixed triple $\big(y_\mu(\sigma_1), z_\alpha(\sigma_2), z_\beta(\sigma_3)\big)$ (with $|y_\mu|=0$ and $|z_\alpha|=|z_\beta|=1$), all three cyclic nested brackets are nonzero and evaluate to
\begin{align}
\left\{ y_\mu(\sigma_1), \{z_\alpha(\sigma_2), z_\beta(\sigma_3)\}_+ \right\} &\cong -\frac{3}{4\kappa^2} (\Gamma_\mu)_{\alpha\beta} H(\sigma_2 - \sigma_3) \left[ H(\sigma_1 - \sigma_2) - H(\sigma_1 - \sigma_3) \right], \label{eq:nested_y_zz}\\
\left\{ z_\alpha(\sigma_2), \{z_\beta(\sigma_3), y_\mu(\sigma_1)\} \right\}_+ &\cong -\frac{1}{4\kappa^2} (\Gamma_\mu)_{\alpha\beta} H(\sigma_1 - \sigma_3) \left[ 2 H(\sigma_2 - \sigma_1) - H(\sigma_2 - \sigma_3) \right], \label{eq:nested_za_zby}\\
-\left\{ z_\beta(\sigma_3), \{y_\mu(\sigma_1), z_\alpha(\sigma_2)\} \right\}_+ &\cong -\frac{1}{4\kappa^2} (\Gamma_\mu)_{\alpha\beta} H(\sigma_1 - \sigma_2) \left[ 2 H(\sigma_3 - \sigma_1) - H(\sigma_3 - \sigma_2) \right]. \label{eq:nested_zb_yza}
\end{align}
Summing (\ref{eq:nested_y_zz})--(\ref{eq:nested_zb_yza}) according to (\ref{eq:Jacobiator_def}) and using $H(-x) = -H(x)$, we obtain the cyclic graded Jacobiator
\begin{align}\label{eq:Jacobi_yzz}
\mathcal{J}\big(y_\mu(\sigma_1), z_\alpha(\sigma_2), z_\beta(\sigma_3)\big) &\cong -\frac{1}{\kappa^2} (\Gamma_\mu)_{\alpha\beta} \Big[ H(\sigma_1 - \sigma_2) H(\sigma_2 - \sigma_3) + H(\sigma_2 - \sigma_3) H(\sigma_3 - \sigma_1) \nonumber\\
&\qquad\qquad\qquad + H(\sigma_3 - \sigma_1) H(\sigma_1 - \sigma_2) \Big].
\end{align}
By an analogous calculation, for $\big(y_\mu(\sigma_1), \bar{z}_\alpha(\sigma_2), \bar{z}_\beta(\sigma_3)\big)$ all three constituent nested brackets take the exact same values (since $\{\bar{z}_\alpha,\bar{z}_\beta\}_+$ has the same positive sign in (\ref{eq:PB_barzbarz}), while the minus sign in (\ref{eq:PB_ybarz}) cancels against the minus sign in front of $\frac{1}{\kappa}\pi_\alpha$ in (\ref{eq:dsigma_barz_explicit})), giving
\begin{align}\label{eq:Jacobi_ybarzbarz}
\mathcal{J}\big(y_\mu(\sigma_1), \bar{z}_\alpha(\sigma_2), \bar{z}_\beta(\sigma_3)\big) &\cong -\frac{1}{\kappa^2} (\Gamma_\mu)_{\alpha\beta} \Big[ H(\sigma_1 - \sigma_2) H(\sigma_2 - \sigma_3) + H(\sigma_2 - \sigma_3) H(\sigma_3 - \sigma_1) \nonumber\\
&\qquad\qquad\qquad + H(\sigma_3 - \sigma_1) H(\sigma_1 - \sigma_2) \Big].
\end{align}
All remaining triples of T-dual supercoordinates have vanishing nested brackets and vanishing graded Jacobiators:
\begin{align}\label{eq:Jacobi_others_zero}
\mathcal{J}(y_\mu, y_\nu, y_\rho) &\cong 0\, , \qquad \mathcal{J}(y_\mu, y_\nu, z_\alpha) \cong 0\, , \qquad \mathcal{J}(y_\mu, y_\nu, \bar{z}_\alpha) \cong 0\, , \qquad \mathcal{J}(y_\mu, z_\alpha, \bar{z}_\beta) \cong 0\, , \nonumber\\
\mathcal{J}(z_\alpha, z_\beta, z_\gamma) &\cong 0\, , \qquad \mathcal{J}(\bar{z}_\alpha, \bar{z}_\beta, \bar{z}_\gamma) \cong 0\, , \qquad \mathcal{J}(z_\alpha, z_\beta, \bar{z}_\gamma) \cong 0\, , \qquad \mathcal{J}(z_\alpha, \bar{z}_\beta, \bar{z}_\gamma) \cong 0\, ,
\end{align}
for arbitrary worldsheet arguments $(\sigma_1,\sigma_2,\sigma_3)$. In particular, for three fermionic coordinates such as $(z_\alpha,z_\beta,z_\gamma)$, the inner bracket $\{z_\beta(\sigma_2),z_\gamma(\sigma_3)\}_+$ depends solely on $x^\mu$, which has vanishing bracket with $\partial_{\sigma_1} z_\alpha(\sigma_1)$.

Remarkably, for any three pairwise distinct worldsheet points $\sigma_1,\sigma_2,\sigma_3 \in [0,2\pi)$ (in any ordering), two of the differences $(\sigma_1-\sigma_2, \sigma_2-\sigma_3, \sigma_3-\sigma_1)$ have the same sign while the third has the opposite sign, so the cyclic step-function combination in (\ref{eq:Jacobi_yzz})--(\ref{eq:Jacobi_ybarzbarz}) evaluates to the universal topological constant $H_{12}H_{23}+H_{23}H_{31}+H_{31}H_{12} = -\frac{1}{4}$ \cite{NikolicObric2018,NikolicObric2019}:
\begin{equation}\label{eq:Jacobi_distinct}
\mathcal{J}\big(y_\mu(\sigma_1), z_\alpha(\sigma_2), z_\beta(\sigma_3)\big) \cong \mathcal{J}\big(y_\mu(\sigma_1), \bar{z}_\alpha(\sigma_2), \bar{z}_\beta(\sigma_3)\big) \cong \frac{1}{4\kappa^2} (\Gamma_\mu)_{\alpha\beta}\, ,
\end{equation}
for all pairwise distinct $\sigma_1,\sigma_2,\sigma_3 \in [0,2\pi)$.
Furthermore, in the closed-string winding configuration $\sigma_1 = \sigma_3 = \bar{\sigma}$ and $\sigma_2 = \bar{\sigma} + 2\pi$ (where $H(-2\pi) = -1$, $H(2\pi) = 1$, and $H(0) = 0$), Eqs.~(\ref{eq:Jacobi_yzz})--(\ref{eq:Jacobi_ybarzbarz}) yield the constant nonassociativity relations
\begin{equation}\label{eq:Jacobi_winding}
\mathcal{J}\big(y_\mu(\bar{\sigma}), z_\alpha(\bar{\sigma} + 2\pi), z_\beta(\bar{\sigma})\big) \cong \mathcal{J}\big(y_\mu(\bar{\sigma}), \bar{z}_\alpha(\bar{\sigma} + 2\pi), \bar{z}_\beta(\bar{\sigma})\big) \cong \frac{1}{\kappa^2} (\Gamma_\mu)_{\alpha\beta}\, .
\end{equation}
Therefore, T-dual superspace in the presence of $\theta,\bar{\theta}$-dependent Rarita-Schwinger fields is genuinely nonassociative, with a constant nonassociativity tensor proportional to $(\Gamma_\mu)_{\alpha\beta}$.

\section{Conclusion}
\label{sec:conclusion}

In this paper we have investigated combined bosonic and fermionic T-dualization of the type IIB superstring in the pure spinor formulation propagating in a background where the Rarita-Schwinger gravitino superfields $\bar{E}_\mu{}^\alpha(\theta) = \bar{\Psi}_\mu{}^\alpha + (\Gamma_\mu\theta)_\gamma f^{\gamma\alpha}$ and $E^\alpha{}_\mu(\bar{\theta}) = \Psi^\alpha{}_\mu + (\Gamma_\mu\bar{\theta})_\gamma f^{\alpha\gamma}$ carry linear dependence on the fermionic coordinates $\theta^\alpha$ and $\bar{\theta}^\alpha$, while the metric $G_{\mu\nu}$, Kalb-Ramond field $B_{\mu\nu}$, and antisymmetric RR flux $f^{\alpha\beta}$ are constant. Working in full compliance with the pure spinor supergravity consistency conditions (\ref{eq:gammapi})--(\ref{eq:barDbarE})---which enforce symmetry of the chiral gamma matrices $(\Gamma_\mu)_{\alpha\beta} = (\Gamma_\mu)_{\beta\alpha}$ as well as the algebraic constraints $(\Gamma_\mu)_{\alpha\beta}\Psi^\beta{}_\nu = 0$, $(\Gamma_\mu)_{\alpha\beta}\bar{\Psi}_\nu{}^\beta = 0$, and $(\Gamma_\mu)_{\alpha\beta}f^{\beta\gamma}(\Gamma_\nu)_{\gamma\delta} = 0$---and within the linear-order approximation in the coordinate-dependent parts of the background fields, we first integrated out the auxiliary fermionic momenta $\pi_\alpha,\bar{\pi}_\alpha$ to pass to the second-order action. The residual local chiral fermionic symmetry $\delta\theta^\alpha = \epsilon^\alpha(\xi^+)$, $\delta\bar{\theta}^\alpha = \bar{\epsilon}^\alpha(\xi^-)$ was fixed consistently via the BRST formalism using a general invertible gauge-fixing matrix $\alpha^{\alpha\beta}$.

We then performed sequential T-dualization along all bosonic and fermionic coordinates along two complementary paths using the generalized Buscher procedure. Along Path~1 ($S \to {}^b S \to {}^{bf} S$), standard Buscher bosonic T-duality yielded a local intermediate theory ${}^b S$ in which linear $\theta,\bar{\theta}$-dependence is induced in the dual RR field ${}^b F^{\alpha\beta}(\theta,\bar{\theta})$; subsequent five-step generalized Buscher fermionic T-dualization introduced the non-local invariant coordinates $\Delta U^{(0)\alpha}, \Delta\bar{U}^{(0)\alpha}$ and local fermionic beta functions ${}^b\beta^\pm_\alpha, {}^b\bar{\beta}^\pm_\alpha$, leading to the non-local fully T-dualized action ${}^{bf} S$. Along Path~2 ($S \to {}^f S \to {}^{fb} S$), generalized Buscher fermionic T-dualization immediately produced a non-local intermediate theory ${}^f S$ whose subsequent bosonic T-dualization yielded ${}^{fb} S$. By explicitly comparing the resulting actions, T-dual background fields, non-local integrals $\Delta U^{(0)\alpha}, \Delta\bar{U}^{(0)\alpha}$, and T-dual transformation laws, we proved that bosonic and fermionic T-dualities commute (${}^{bf} S = {}^{fb} S$). Notably, the stage at which the theory transitions from a local (geometric) to a non-local (non-geometric) description is reversed relative to the $x^\mu$-dependent RR background of Ref.~\cite{NikolicObric2022Combined}: there bosonic T-duality triggered non-locality, whereas here fermionic T-duality is responsible for the transition to a non-geometric phase.

Using the canonical $\sigma$-derivative form of the T-dual transformation laws together with the canonical graded Poisson brackets of the gauge-fixed initial theory, we derived the full equal-$\tau$ graded Poisson bracket algebra (\ref{eq:PB_yy})--(\ref{eq:PB_zbarz}) and graded Jacobiators (\ref{eq:Jacobi_yzz})--(\ref{eq:Jacobi_others_zero}) of the T-dual supercoordinates $(y_\mu,z_\alpha,\bar{z}_\alpha)$. Whereas the bosonic dual coordinates remain mutually commutative ($\{y_\mu,y_\nu\} \cong 0$), the local fermionic beta functions generate both mixed bosonic-fermionic noncommutativity $\{y_\mu(\sigma),z_\alpha(\bar{\sigma})\}$ and $\{y_\mu(\sigma),\bar{z}_\alpha(\bar{\sigma})\}$ linear in $\bar{\theta}^\beta$ and $\theta^\beta$, and non-anticommutativity of same-chirality fermionic T-dual coordinates, $\{z_\alpha(\sigma),z_\beta(\bar{\sigma})\}_+ \cong \frac{3}{4\kappa}(\Gamma_\mu)_{\alpha\beta}[x^\mu(\sigma)-x^\mu(\bar{\sigma})]H(\sigma-\bar{\sigma})$ and $\{\bar{z}_\alpha(\sigma),\bar{z}_\beta(\bar{\sigma})\}_+ \cong \frac{3}{4\kappa}(\Gamma_\mu)_{\alpha\beta}[x^\mu(\sigma)-x^\mu(\bar{\sigma})]H(\sigma-\bar{\sigma})$ in Eqs.~(\ref{eq:PB_zz})--(\ref{eq:PB_barzbarz}). In the closed-string winding sector $\sigma - \bar{\sigma} = 2\pi$, these anticommutators reduce to the quantized topological relations $\{z_\alpha(\sigma+2\pi),z_\beta(\sigma)\}_+ \cong \{\bar{z}_\alpha(\sigma+2\pi),\bar{z}_\beta(\sigma)\}_+ \cong \frac{3\pi}{2\kappa}(\Gamma_\mu)_{\alpha\beta} N^\mu$ in Eqs.~(\ref{eq:PB_wind_zz})--(\ref{eq:PB_wind_barzbarz}). Moreover, evaluating the cyclic graded Jacobiators revealed that T-dual superspace is genuinely nonassociative, with constant mixed graded Jacobiators $\mathcal{J}(y_\mu,z_\alpha,z_\beta)$ and $\mathcal{J}(y_\mu,\bar{z}_\alpha,\bar{z}_\beta)$ proportional to $\frac{1}{\kappa^2}(\Gamma_\mu)_{\alpha\beta}$.

A central physical outcome of the present work is that it resolves an open question left by earlier closed-superstring T-duality studies \cite{NikolicObricSazdovic2022,ObricNikolic2022General,NikolicObric2022Combined} (see also Refs.~\cite{NikolicObric2024Double,DedicNikolicObric2026}) and provides an explicit closed-string T-dual realization of a longstanding hypothesis on the emergence of bosonic coordinates from fermionic non-anticommutativity. Originating with the supersymmetric particle model of Schwarz and van Nieuwenhuizen \cite{SchwarzVanNieuwenhuizen}---who proposed that bosonic spacetime coordinates could arise as graded Poisson brackets of fundamental fermionic coordinates while bosonic brackets remain zero---and formulated in ten-dimensional covariant superstring theory by de Boer, Grassi, and van Nieuwenhuizen \cite{deBoerGrassiVanNieuwenhuizen} as well as Grassi and Tamassia \cite{GrassiTamassia} (generalizing four-dimensional RR graviphoton superspace deformations \cite{OoguriVafa2003,Seiberg2003}), this hypothesis suggested that a linearly $x^\mu$-dependent RR background flux should induce fermionic non-anticommutativity proportional to the bosonic coordinates $x^\mu$. Motivated explicitly by Refs.~\cite{SchwarzVanNieuwenhuizen,deBoerGrassiVanNieuwenhuizen,GrassiTamassia}, our earlier investigations analyzed the pure spinor type II superstring with a linearly $x^\mu$-dependent RR field strength $F^{\alpha\beta}(x) = f^{\alpha\beta} + C_\mu^{\alpha\beta} x^\mu$ \cite{NikolicObricSazdovic2022,ObricNikolic2022General,NikolicObric2022Combined}; however, even after performing full combined bosonic and fermionic T-dualization \cite{NikolicObric2022Combined}, the dual fermionic coordinates remained strictly anticommutative ($\{z_\alpha,z_\beta\}_+ = \{\bar{z}_\alpha,\bar{z}_\beta\}_+ = 0$) because an $x^\mu$-dependent RR background carries no $\theta^\alpha,\bar{\theta}^\alpha$-dependence and therefore generates no fermionic $\beta^0_\alpha,\bar{\beta}^0_\alpha$ shifts in $\partial_\sigma z_\alpha \propto \bar{\pi}_\alpha$ and $\partial_\sigma\bar{z}_\alpha \propto \pi_\alpha$. Here we see precisely how pure spinor superstring theory realizes the conjectured $x^\mu$-proportional fermionic anticommutator under T-duality---and does so without even requiring simultaneous $x^\mu$- and $\theta,\bar{\theta}$-dependence in the starting background as previously anticipated in Refs.~\cite{ObricNikolic2022General,NikolicObric2022Combined}: a constant RR flux $f^{\alpha\beta}$ couples to the $\theta^\alpha,\bar{\theta}^\alpha$-linear expansion of the Rarita-Schwinger gravitino superfields $\bar{E}_\mu{}^\alpha(\theta)$ and $E^\alpha{}_\mu(\bar{\theta})$ via the supergravity differential constraints (\ref{eq:barDbarE}) \cite{GrassiTamassia}, generating the local fermionic shifts $\bar{\beta}^0_\alpha(x,\bar{\theta})$ and $\beta^0_\alpha(x,\theta)$ bilinear in $x^\mu$ and $(\bar{\theta}^\beta,\theta^\beta)$, whose canonical anticommutators with $(\bar{\pi}_\alpha,\pi_\alpha)$ directly yield Eqs.~(\ref{eq:PB_zz})--(\ref{eq:PB_barzbarz}) and (\ref{eq:PB_wind_zz})--(\ref{eq:PB_wind_barzbarz}) while preserving $\{y_\mu,y_\nu\} \cong 0$.

A natural direction for future investigation is to reformulate the simultaneous bosonic and fermionic T-duality of this $\theta,\bar{\theta}$-dependent Rarita-Schwinger model in double superspace \cite{Tseytlin1990,Siegel1993,HullZwiebach2009,HohmKwak2012,NikolicSazdovic2017Double,DedicNikolicObric2026} spanned by the doubled supercoordinate $Z^M = (x^\mu, \theta^\alpha, \bar{\theta}^\alpha, y_\mu, z_\alpha, \bar{z}_\alpha)^T$. In that framework, full T-duality is realized manifestly as a coordinate permutation ${}^\star Z^M = T^M{}_N Z^N$, encoding all background superfields into chiral $O(d,d)$ generalized metrics $\mathcal{H}_{\pm MN}$ while the local fermionic $\beta^\pm_\alpha, \bar{\beta}^\pm_\alpha$ functions give rise to superspace double currents $J_{\pm M}$. It would also be interesting to examine the general case in which the algebraic gamma-tracelessness projections on the constant gravitino components are relaxed, so as to clarify the interplay of all higher gravitino cross-couplings under combined T-duality.

\appendix

\section{Derivation of local fermionic \texorpdfstring{$\beta^\pm_\alpha$ and $\bar{\beta}^\pm_\alpha$}{beta and bar-beta} functions}
\label{app:beta}

In this appendix we present the explicit derivation of the local fermionic beta functions (\ref{eq:bbeta_path1})--(\ref{eq:beta_path1}) and (\ref{eq:bbeta_path2})--(\ref{eq:beta_path2}), following the worldsheet antisymmetrization and partial integration prescription of Appendix~A of Ref.~\cite{NikolicObricSazdovic2022}.

Consider first Path~2 ($S \to {}^f S$), where the $\Delta U, \Delta\bar{U}$-dependent part of $S_{aux,f}/\kappa$ in (\ref{eq:S_DeltaU_path2}) is
\begin{equation}\label{eq:app_S_DeltaU}
\frac{S_{\Delta U,\Delta\bar{U}}}{\kappa} = \frac{1}{2} \int_{\Sigma} d^2\xi \left[ \bar{u}_+^\alpha (\Gamma_\mu)_{\alpha\gamma} \Delta\bar{U}^\gamma \partial_- x^\mu + \partial_+ x^\mu \Delta U^\gamma (\Gamma_\mu)_{\gamma\beta} u_-^\beta \right].
\end{equation}
When varying $S_{aux,f}/\kappa$ with respect to the fermionic gauge fields $u_\pm^\alpha$ and $\bar{u}_\pm^\alpha$, the variations with respect to the explicit factors $\bar{u}_+^\alpha$ and $u_-^\beta$ (holding $\Delta U,\Delta\bar{U}$ fixed) are already incorporated into $\bar{E}_\mu{}^\alpha(\Delta U)$ and $E^\beta{}_\nu(\Delta\bar{U})$ in (\ref{eq:f_eom_bup})--(\ref{eq:f_eom_um}). The local beta functions $\beta^\pm_\alpha$ and $\bar{\beta}^\pm_\alpha$ encode the remaining variation with respect to $\Delta U^\gamma$ and $\Delta\bar{U}^\gamma$ themselves:
\begin{equation}\label{eq:app_var_split}
\delta_{\Delta U,\Delta\bar{U}} \left( \frac{S_{aux,f}}{\kappa} \right) = \int_{\Sigma} d^2\xi \left( \delta u_+^\alpha \, \beta^+_\alpha + \delta u_-^\alpha \, \beta^-_\alpha + \delta \bar{u}_+^\alpha \, \bar{\beta}^+_\alpha + \delta \bar{u}_-^\alpha \, \bar{\beta}^-_\alpha \right).
\end{equation}
Because $\Delta U^\gamma$ and $\Delta\bar{U}^\gamma$ already stand in the first-order coordinate-dependent terms, within (\ref{eq:app_var_split}) the multiplying gauge fields $\bar{u}_+^\alpha$ and $u_-^\beta$ are evaluated at zeroth order, $\bar{u}_+^{(0)\alpha} = \partial_+ \bar{U}^{(0)\alpha}$ and $u_-^{(0)\beta} = \partial_- U^{(0)\beta}$ (we abbreviate $U^\beta \equiv \Delta U^{(0)\beta}$ and $\bar{U}^\alpha \equiv \Delta\bar{U}^{(0)\alpha}$ below).

Recall that in worldsheet coordinates $\xi^m = (\xi^0=\tau, \xi^1=\sigma)$ with $\partial_\pm = \partial_0 \pm \partial_1$, $\eta^{00} = -\eta^{11} = 1$, and $\epsilon^{10} = -\epsilon^{01} = 1$, any light-cone product $\partial_+ A \, \partial_- B$ decomposes into symmetric and antisymmetric worldsheet parts as
\begin{equation}\label{eq:app_ws_decomp}
\partial_+ A \, \partial_- B = \eta^{mn} \partial_m A \, \partial_n B + \epsilon^{mn} \partial_m A \, \partial_n B\, , \qquad \epsilon^{mn} \partial_m A \, \partial_n B = \frac{1}{2} \left( \partial_+ A \, \partial_- B - \partial_- A \, \partial_+ B \right),
\end{equation}
corresponding in light-cone indices $\xi^\pm = \frac{1}{2}(\tau \pm \sigma)$ to $\epsilon^{+-} = -\epsilon^{-+} = \frac{1}{2}$. Following the prescription of Appendix~A of Ref.~\cite{NikolicObricSazdovic2022}, we replace $\partial_+ A \, \partial_- B \to \epsilon^{mn} \partial_m A \, \partial_n B$ in the coordinate-dependent terms so that the action enjoys shift symmetry up to surface terms and yields local equations of motion.

For the $\Delta\bar{U}^\gamma$ variation of the first term in (\ref{eq:app_S_DeltaU}), moving the Grassmann-odd variation $\delta\Delta\bar{U}^\gamma$ to the left past the Grassmann-odd factor $\partial_+ \bar{U}^\alpha$ produces a minus sign (while $\partial_- x^\mu$ and $(\Gamma_\mu)_{\alpha\gamma} = (\Gamma_\mu)_{\gamma\alpha}$ are Grassmann-even):
\begin{align}\label{eq:app_bbeta_steps}
\delta_{\Delta\bar{U}} \left( \frac{S_{\Delta\bar{U}}}{\kappa} \right) &= -\frac{1}{2} \int_{\Sigma} d^2\xi \, (\delta\Delta\bar{U}^\gamma) (\Gamma_\mu)_{\gamma\alpha} (\partial_+ \bar{U}^\alpha) (\partial_- x^\mu) \nonumber\\
&\longrightarrow -\frac{1}{2} \int_{\Sigma} d^2\xi \, \epsilon^{mn} (\delta\Delta\bar{U}^\gamma) (\Gamma_\mu)_{\gamma\alpha} (\partial_m \bar{U}^\alpha) (\partial_n x^\mu) \nonumber\\
&= -\frac{1}{4} \int_{\Sigma} d^2\xi \, \epsilon^{mn} (\delta\Delta\bar{U}^\gamma) (\Gamma_\mu)_{\gamma\alpha} \left[ (\partial_m \bar{U}^\alpha)(\partial_n x^\mu) - (\partial_n \bar{U}^\alpha)(\partial_m x^\mu) \right] \nonumber\\
&= \frac{1}{4} \int_{\Sigma} d^2\xi \, \epsilon^{mn} (\partial_m \delta\Delta\bar{U}^\gamma) (\Gamma_\mu)_{\gamma\alpha} \left[ \bar{U}^\alpha (\partial_n x^\mu) - (\partial_n \bar{U}^\alpha) x^\mu \right] \nonumber\\
&= \frac{1}{4} \int_{\Sigma} d^2\xi \, \epsilon^{mn} \delta\bar{u}_m^\gamma (\Gamma_\mu)_{\gamma\alpha} \left[ \bar{U}^\alpha \partial_n x^\mu - (\partial_n \bar{U}^\alpha) x^\mu \right],
\end{align}
where in the fourth line we integrated $\partial_m$ by parts in both terms, dropped boundary terms for trivial worldsheet topology, and used $\epsilon^{mn}\partial_m\partial_n x^\mu = 0$ and $\epsilon^{mn}\partial_m\partial_n \bar{U}^\alpha = 0$, while in the fifth line we used $\partial_m \delta\Delta\bar{U}^\gamma = \delta\bar{u}_m^\gamma$. Expanding (\ref{eq:app_bbeta_steps}) in light-cone components via $\epsilon^{mn}\delta\bar{u}_m^\gamma \partial_n = \epsilon^{+-}\delta\bar{u}_+^\gamma \partial_- + \epsilon^{-+}\delta\bar{u}_-^\gamma \partial_+ = \frac{1}{2}(\delta\bar{u}_+^\gamma \partial_- - \delta\bar{u}_-^\gamma \partial_+)$ gives
\begin{equation}\label{eq:app_bbeta_res}
\bar{\beta}^\pm_\alpha(x,\bar{U}^{(0)}) = \pm \frac{1}{8} (\Gamma_\mu)_{\alpha\beta} \left( \bar{U}^{(0)\beta} \partial_\mp x^\mu - \partial_\mp \bar{U}^{(0)\beta} \, x^\mu \right),
\end{equation}
which is Eq.~(\ref{eq:bbeta_path2}).

Similarly, for the $\Delta U^\gamma$ variation of the second term in (\ref{eq:app_S_DeltaU}), moving the Grassmann-odd variation $\delta\Delta U^\gamma$ to the left past the Grassmann-even factor $\partial_+ x^\mu$ introduces \emph{no} Grassmann sign (while $\epsilon^{mn}\partial_m x^\mu \partial_n U^\beta = -\epsilon^{mn}\partial_m U^\beta \partial_n x^\mu$):
\begin{align}\label{eq:app_beta_steps}
\delta_{\Delta U} \left( \frac{S_{\Delta U}}{\kappa} \right) &= \frac{1}{2} \int_{\Sigma} d^2\xi \, (\delta\Delta U^\gamma) (\Gamma_\mu)_{\gamma\beta} (\partial_+ x^\mu) (\partial_- U^\beta) \nonumber\\
&\longrightarrow \frac{1}{4} \int_{\Sigma} d^2\xi \, \epsilon^{mn} (\delta\Delta U^\gamma) (\Gamma_\mu)_{\gamma\beta} \left[ (\partial_m x^\mu)(\partial_n U^\beta) - (\partial_n x^\mu)(\partial_m U^\beta) \right] \nonumber\\
&= \frac{1}{4} \int_{\Sigma} d^2\xi \, \epsilon^{mn} \delta u_m^\gamma (\Gamma_\mu)_{\gamma\beta} \left[ (\partial_n x^\mu) U^\beta - x^\mu (\partial_n U^\beta) \right] \nonumber\\
&= \frac{1}{4} \int_{\Sigma} d^2\xi \, \epsilon^{mn} \delta u_m^\gamma (\Gamma_\mu)_{\gamma\beta} \left[ U^\beta \partial_n x^\mu - (\partial_n U^\beta) x^\mu \right],
\end{align}
since $x^\mu$ and $\partial_n x^\mu$ are Grassmann-even and commute with $U^\beta$ and $\partial_n U^\beta$. Expanding in light-cone components with $\epsilon^{+-} = -\epsilon^{-+} = \frac{1}{2}$ yields
\begin{equation}\label{eq:app_beta_res}
\beta^\pm_\alpha(x,U^{(0)}) = \pm \frac{1}{8} (\Gamma_\mu)_{\alpha\beta} \left( U^{(0)\beta} \partial_\mp x^\mu - \partial_\mp U^{(0)\beta} \, x^\mu \right),
\end{equation}
which is Eq.~(\ref{eq:beta_path2}).

Finally, for Path~1 (${}^b S \to {}^{bf} S$), collecting all $\Delta U$- and $\Delta\bar{U}$-linear terms in ${}^b S_{aux,f}/\kappa$ from (\ref{eq:bFinv_linear}) and (\ref{eq:bS_expanded}) gives
\begin{align}\label{eq:app_path1_DeltaU}
\frac{{}^b S_{\Delta U,\Delta\bar{U}}}{\kappa} = \frac{1}{2} \int_{\Sigma} d^2\xi &\left\{ \bar{u}_+^\beta (\Gamma_\mu \Delta\bar{U})_\beta \left[ -\frac{1}{2} \breve{\Theta}_-^{\mu\nu} \left( \partial_- y_\nu + \bar{\Psi}_\nu{}^\delta (f^{-1})_{\delta\alpha} u_-^\alpha \right) \right] \right. \nonumber\\
&\left. + \left[ \frac{1}{2} \left( \partial_+ y_\nu - \bar{u}_+^\beta (f^{-1})_{\beta\gamma} \Psi^\gamma{}_\nu \right) \breve{\Theta}_-^{\nu\mu} \right] (\Gamma_\mu \Delta U)_\alpha u_-^\alpha \right\}.
\end{align}
Substituting the zeroth-order gauge fields (\ref{eq:u0_pm2}) into the two square brackets in (\ref{eq:app_path1_DeltaU}) and simplifying via the Woodbury identities (\ref{eq:woodbury_breveTheta})--(\ref{eq:woodbury_pushthrough}), the two brackets reduce identically to $\partial_- V^{(0)\mu}$ and $\partial_+ V^{(0)\mu}$ defined by (\ref{eq:V0_def}):
\begin{align}
-\frac{1}{2} \breve{\Theta}_-^{\mu\nu} \left( \partial_- y_\nu + \bar{\Psi}_\nu{}^\delta (f^{-1})_{\delta\alpha} u_-^{(0)\alpha} \right) &= -\frac{1}{2} \Theta_-^{\mu\nu} \left( \partial_- y_\nu - \bar{\Psi}_\nu{}^\alpha \partial_- z_\alpha \right) = \partial_- V^{(0)\mu}\, , \label{eq:app_dmV0}\\
\frac{1}{2} \left( \partial_+ y_\nu - \bar{u}_+^{(0)\beta} (f^{-1})_{\beta\gamma} \Psi^\gamma{}_\nu \right) \breve{\Theta}_-^{\nu\mu} &= \frac{1}{2} \left( \partial_+ y_\nu - \partial_+ \bar{z}_\alpha \Psi^\alpha{}_\nu \right) \Theta_-^{\nu\mu} = \partial_+ V^{(0)\mu}\, . \label{eq:app_dpV0}
\end{align}
Hence (\ref{eq:app_path1_DeltaU}) has the exact form of (\ref{eq:app_S_DeltaU}) with $x^\mu \to V^{(0)\mu}$, immediately yielding (\ref{eq:bbeta_path1})--(\ref{eq:beta_path1}).

\section{Integration of graded Poisson brackets of \texorpdfstring{$\sigma$}{sigma}-derivatives}
\label{app:brackets}

In this appendix we demonstrate how the equal-$\tau$ graded Poisson brackets (\ref{eq:PB_yy})--(\ref{eq:PB_zbarz}) and nested brackets (\ref{eq:nested_y_zz})--(\ref{eq:nested_zb_yza}) are extracted by integrating the $\sigma$-derivative graded brackets (\ref{eq:dPB_yy})--(\ref{eq:dPB_zbarz}), following Refs.~\cite{DavidovicNikolicSazdovic2014,NikolicObric2018,NikolicObric2019,NikolicObricSazdovic2022}.

For any pair of T-dual supercoordinates $X_A(\sigma)$ and $Y_B(\bar{\sigma})$, writing $\Delta X_A(\sigma_0,\sigma) \equiv \int_{\sigma_0}^\sigma d\sigma_1 \, \partial_{\sigma_1} X_A(\sigma_1) = X_A(\sigma) - X_A(\sigma_0)$, bilinearity of the graded Poisson bracket implies
\begin{align}\label{eq:app_double_int}
\{\Delta X_A(\sigma_0,\sigma), \Delta Y_B(\bar{\sigma}_0,\bar{\sigma})\} &= \int_{\sigma_0}^\sigma d\sigma_1 \int_{\bar{\sigma}_0}^{\bar{\sigma}} d\sigma_2 \, \{\partial_{\sigma_1} X_A(\sigma_1), \partial_{\sigma_2} Y_B(\sigma_2)\} \nonumber\\
&= \{X_A(\sigma), Y_B(\bar{\sigma})\} - \{X_A(\sigma), Y_B(\bar{\sigma}_0)\} \nonumber\\
&\quad - \{X_A(\sigma_0), Y_B(\bar{\sigma})\} + \{X_A(\sigma_0), Y_B(\bar{\sigma}_0)\}\, .
\end{align}
On the circle $\sigma \in [0,2\pi]$ with periodic delta function $\delta(s) = \frac{1}{2\pi}\sum_{n\in\mathbb{Z}} e^{ins}$, we introduce the odd step function \cite{NikolicObricSazdovic2022}
\begin{equation}\label{eq:H_step_def}
H(x) = \int_0^x ds \, \delta(s) = \frac{1}{2\pi} \sum_{n\in\mathbb{Z}} \int_0^x ds \, e^{ins} = \begin{cases}
0\, , & \text{if } x = 0\, , \\
\frac{1}{2}\, , & \text{if } 0 < x < 2\pi\, , \\
1\, , & \text{if } x = 2\pi\, ,
\end{cases}
\end{equation}
satisfying $H(-x) = -H(x)$ and $H'(x) = \delta(x)$.

For any smooth worldsheet field $f(\sigma)$ and constants $c_1, c_2$, let us differentiate the two-point expression $G(\sigma_1,\sigma_2) = [c_1 f(\sigma_1) + c_2 f(\sigma_2)] H(\sigma_1 - \sigma_2)$ sequentially with respect to $\sigma_1$ and $\sigma_2$. Using $\partial_{\sigma_1} H(\sigma_1 - \sigma_2) = \delta(\sigma_1 - \sigma_2)$ and $f(\sigma_1)\delta(\sigma_1 - \sigma_2) = f(\sigma_2)\delta(\sigma_1 - \sigma_2)$, we first obtain
\begin{equation}\label{eq:app_d1G}
\partial_{\sigma_1} G(\sigma_1,\sigma_2) = c_1 f'(\sigma_1) H(\sigma_1 - \sigma_2) + (c_1 + c_2) f(\sigma_2) \delta(\sigma_1 - \sigma_2)\, .
\end{equation}
Differentiating (\ref{eq:app_d1G}) with respect to $\sigma_2$ and using $\partial_{\sigma_2} H(\sigma_1 - \sigma_2) = -\delta(\sigma_1 - \sigma_2)$ yields the distributional identity
\begin{equation}\label{eq:app_d1d2G}
\partial_{\sigma_2} \partial_{\sigma_1} \Big( \left[ c_1 f(\sigma_1) + c_2 f(\sigma_2) \right] H(\sigma_1 - \sigma_2) \Big) = c_2 f'(\sigma_2) \delta(\sigma_1 - \sigma_2) + (c_1 + c_2) f(\sigma_2) \partial_{\sigma_2} \delta(\sigma_1 - \sigma_2)\, .
\end{equation}

We can now extract all nontrivial brackets directly from (\ref{eq:app_double_int}) and (\ref{eq:app_d1d2G}):
\begin{enumerate}
\item For $\{y_\mu(\sigma), z_\alpha(\bar{\sigma})\}$ in (\ref{eq:dPB_yz}), the right-hand side has $f(\sigma_2) = \bar{\theta}^\beta(\sigma_2)$ with coefficients $c_2 = -1$ and $c_1 + c_2 = 1 \Rightarrow c_1 = 2$. Integrating over $\sigma_1 \in [\sigma_0,\sigma]$ and $\sigma_2 \in [\bar{\sigma}_0,\bar{\sigma}]$ in (\ref{eq:app_double_int}) and identifying the $(\sigma,\bar{\sigma})$ endpoint contribution immediately gives (\ref{eq:PB_yz}); setting $f(\sigma_2) = \theta^\beta(\sigma_2)$ with the opposite overall sign from (\ref{eq:dPB_ybarz}) yields (\ref{eq:PB_ybarz}).
\item For $\{z_\alpha(\sigma), z_\beta(\bar{\sigma})\}_+$ in (\ref{eq:dPB_zz}), we have the sum of two distributions with $f = x^\mu$: the first line of (\ref{eq:dPB_zz}) corresponds to $c_1 = 2, c_2 = -1$, giving $[2 x^\mu(\sigma) - x^\mu(\bar{\sigma})]H(\sigma - \bar{\sigma})$, while the second line is obtained from the first by exchanging $\sigma_1 \leftrightarrow \sigma_2$, giving $[2 x^\mu(\bar{\sigma}) - x^\mu(\sigma)]H(\bar{\sigma} - \sigma) = [x^\mu(\sigma) - 2 x^\mu(\bar{\sigma})]H(\sigma - \bar{\sigma})$. Adding the two contributions yields $3[x^\mu(\sigma) - x^\mu(\bar{\sigma})]H(\sigma - \bar{\sigma})$, proving (\ref{eq:PB_zz}) (and identically (\ref{eq:PB_barzbarz})). Indeed, setting $c_1 = 3, c_2 = -3$ in (\ref{eq:app_d1d2G}) produces $-3 \partial_{\sigma_2} x^\mu(\sigma_2) \delta(\sigma_1 - \sigma_2)$, which equals the distributional reduction of (\ref{eq:dPB_zz}) via $x^\mu(\sigma_1)\partial_{\sigma_1}\delta(\sigma_1 - \sigma_2) = -\partial_{\sigma_2}[x^\mu(\sigma_2)\delta(\sigma_1 - \sigma_2)]$.
\item Finally, to compute the nested brackets (\ref{eq:nested_y_zz})--(\ref{eq:nested_zb_yza}), one performs a single integration over the outer coordinate using $\int_{\sigma_0}^{\sigma_a} ds \, \delta(s - \sigma_b) = H(\sigma_a - \sigma_b) - H(\sigma_0 - \sigma_b)$ and extracts the $\sigma_a$-dependent endpoint term. For example, from (\ref{eq:dsigma_y}) and (\ref{eq:PB_zz}),
\begin{align}\label{eq:app_nested_example}
\left\{ \partial_{\sigma_1} y_\mu(\sigma_1), \{z_\alpha(\sigma_2), z_\beta(\sigma_3)\}_+ \right\} &\cong \frac{3}{4\kappa^2} (\Gamma_\nu)_{\alpha\beta} H(\sigma_2 - \sigma_3) \{\pi_\mu(\sigma_1), x^\nu(\sigma_2) - x^\nu(\sigma_3)\} \nonumber\\
&= -\frac{3}{4\kappa^2} (\Gamma_\mu)_{\alpha\beta} H(\sigma_2 - \sigma_3) \left[ \delta(\sigma_1 - \sigma_2) - \delta(\sigma_1 - \sigma_3) \right],
\end{align}
whose single integration over $\sigma_1$ yields (\ref{eq:nested_y_zz}).
\end{enumerate}

\end{document}